\documentclass[11pt]{article}
\usepackage[letterpaper,margin=1in]{geometry}
\usepackage[T1]{fontenc}
\usepackage[utf8]{inputenc}
\usepackage{newtxtext}
\usepackage[varqu,scaled=0.95]{zi4}
\usepackage{textcomp}
\usepackage{newunicodechar}
\usepackage{graphicx}
\usepackage{array,booktabs,longtable}
\usepackage[dvipsnames]{xcolor}
\usepackage{framed}
\usepackage{fvextra}
\usepackage[labelfont=bf,labelsep=period,font=small,justification=justified,singlelinecheck=false]{caption}
\usepackage[super,sort&compress,comma]{natbib}
\usepackage[parfill]{parskip}
\usepackage{microtype}
\usepackage[colorlinks=true,linkcolor=MidnightBlue,citecolor=MidnightBlue,urlcolor=MidnightBlue,
            pdftitle={SCALE Catalysis: A Community Framework for Evolving Knowledge},
            pdfauthor={Hongliang Xin et al.},
            pdfkeywords={catalysis informatics, knowledge graphs, agentic AI, data infrastructure, FAIR principles},
            bookmarksopen=true]{hyperref}
\usepackage{xurl}
\newunicodechar{°}{\textdegree}
\newunicodechar{₂}{\textsubscript{2}}
\newunicodechar{₃}{\textsubscript{3}}
\newunicodechar{¹}{\textsuperscript{1}}
\newunicodechar{½}{\textonehalf}
\newunicodechar{¾}{\textthreequarters}
\newunicodechar{×}{\texttimes}
\newunicodechar{…}{\ldots}
\newunicodechar{⁻}{\textsuperscript{\textminus}}
\newunicodechar{−}{\textminus}
\newunicodechar{→}{\textrightarrow}

\definecolor{shadecolor}{gray}{0.94}
\newenvironment{codeblock}{\begin{snugshade}}{\end{snugshade}}

\begin{document}

\begin{center}
{\LARGE\bfseries SCALE Catalysis: A Community Framework for Evolving Knowledge\par}
\end{center}

Hongliang Xin\textsuperscript{1,*}, Frederick G. Baddour\textsuperscript{2}, Elizabeth J. Biddinger\textsuperscript{3}, Juliana S. A. Carneiro\textsuperscript{4}, Fanglin Che\textsuperscript{5}, Kamal Choudhary\textsuperscript{6}, Sutanay Choudhury\textsuperscript{7,*}, Phillip Christopher\textsuperscript{8,*}, Massimiliano Delferro\textsuperscript{9}, Raúl Díaz\textsuperscript{1}, Rui Ding\textsuperscript{10}, Anatoly I. Frenkel\textsuperscript{11,12}, Rebecca Fushimi\textsuperscript{13}, Joseph A. Gauthier\textsuperscript{14,*}, Bryan R. Goldsmith\textsuperscript{15,*}, Rajamani Gounder\textsuperscript{16}, Lars C. Grabow\textsuperscript{17,18}, G. T. Kasun Kalhara Gunasooriya\textsuperscript{19}, Tanjin He\textsuperscript{20}, Guoxiang Hu\textsuperscript{21,22,*}, Ayman M. Karim\textsuperscript{23}, John R. Kitchin\textsuperscript{24}, Heather J. Kulik\textsuperscript{25,26,*}, Stephanie Kwon\textsuperscript{27}, Jaehyung Lee\textsuperscript{6}, Wan-Lu Li\textsuperscript{28}, Suljo Linic\textsuperscript{15}, Chong Liu\textsuperscript{29}, Cong Liu\textsuperscript{9,*}, Fudong Liu\textsuperscript{30}, Andrew J. Medford\textsuperscript{31}, Tianyou Mou\textsuperscript{1,*}, Sukrit Mukhopadhyay\textsuperscript{32,*}, Mariefel V. Olarte\textsuperscript{7}, Joel A. Paulson\textsuperscript{33,*}, Jiayu Peng\textsuperscript{34,*}, Cory Phillips\textsuperscript{35}, Marc D. Porosoff\textsuperscript{36}, Long Qi\textsuperscript{37}, Robert M. Rioux\textsuperscript{38,39}, Joshua A. Schaidle\textsuperscript{40}, Marcel Schreier\textsuperscript{33,*}, Yuyan Shao\textsuperscript{7}, Wendy J. Shaw\textsuperscript{7}, Kara J. Stowers\textsuperscript{41}, Ji Su\textsuperscript{42}, Tibor Szilvási\textsuperscript{43}, Johannes Voss\textsuperscript{44}, Kirsten T. Winther\textsuperscript{44}, Qin Wu\textsuperscript{45}, Victor M. Zavala\textsuperscript{33}, Zisheng Zhang\textsuperscript{46}, Huiyuan Zhu\textsuperscript{23,47}

\begingroup\small\setlength{\parskip}{2pt plus 1pt}

* Corresponding authors. Email: \href{mailto:hxin@vt.edu}{\nolinkurl{hxin@vt.edu}} (H.X.), \href{mailto:pchristopher@ucsb.edu}{\nolinkurl{pchristopher@ucsb.edu}} (P.C.), \href{mailto:sutanay.choudhury@pnnl.gov}{\nolinkurl{sutanay.choudhury@pnnl.gov}} (S.C.), \href{mailto:joe.gauthier@ttu.edu}{\nolinkurl{joe.gauthier@ttu.edu}} (J.A.G.), \href{mailto:bgoldsm@umich.edu}{\nolinkurl{bgoldsm@umich.edu}} (B.R.G.), \href{mailto:emma.hu@mse.gatech.edu}{\nolinkurl{emma.hu@mse.gatech.edu}} (G.H.), \href{mailto:hjkulik@mit.edu}{\nolinkurl{hjkulik@mit.edu}} (H.J.K.), \href{mailto:congliu@anl.gov}{\nolinkurl{congliu@anl.gov}} (Cong L.), \href{mailto:tianyou@vt.edu}{\nolinkurl{tianyou@vt.edu}} (T.M.), \href{mailto:sukrit.mukhopadhyay@standardindustries.com}{\nolinkurl{sukrit.mukhopadhyay@standardindustries.com}} (S.M.), \href{mailto:joel.paulson@wisc.edu}{\nolinkurl{joel.paulson@wisc.edu}} (J.A.P.), \href{mailto:jypeng@buffalo.edu}{\nolinkurl{jypeng@buffalo.edu}} (J.P.), \href{mailto:mschreier2@wisc.edu}{\nolinkurl{mschreier2@wisc.edu}} (M.S.).

\textsuperscript{1}Department of Chemical Engineering, Virginia Tech, Blacksburg, Virginia, United States

\textsuperscript{2}Catalytic Carbon Transformation \& Scale-Up Center, National Laboratory of the Rockies, Golden, Colorado, United States

\textsuperscript{3}Department of Chemical Engineering, The City College of New York, City University of New York, New York, New York, United States

\textsuperscript{4}Department of Chemical Engineering, Columbia University, New York, New York, United States

\textsuperscript{5}Department of Chemical Engineering, Worcester Polytechnic Institute, Worcester, Massachusetts, United States

\textsuperscript{6}Department of Materials Science and Engineering, Johns Hopkins University, Baltimore, Maryland, United States

\textsuperscript{7}Pacific Northwest National Laboratory, Richland, Washington, United States

\textsuperscript{8}Department of Chemical Engineering, University of California, Santa Barbara, Santa Barbara, California, United States

\textsuperscript{9}Chemical Sciences and Engineering Division, Argonne National Laboratory, Lemont, Illinois, United States

\textsuperscript{10}Pritzker School of Molecular Engineering, University of Chicago, Chicago, Illinois, United States

\textsuperscript{11}Department of Materials Science and Chemical Engineering, Stony Brook University, Stony Brook, New York, United States

\textsuperscript{12}Chemistry Division, Brookhaven National Laboratory, Upton, New York, United States

\textsuperscript{13}Idaho National Laboratory, Idaho Falls, Idaho, United States

\textsuperscript{14}Department of Chemical Engineering, Texas Tech University, Lubbock, Texas, United States

\textsuperscript{15}Department of Chemical Engineering, University of Michigan, Ann Arbor, Michigan, United States

\textsuperscript{16}Charles D. Davidson School of Chemical Engineering, Purdue University, West Lafayette, Indiana, United States

\textsuperscript{17}William A. Brookshire Department of Chemical and Biomolecular Engineering and Texas Center for Superconductivity (TcSUH), University of Houston, Houston, Texas, United States

\textsuperscript{18}Department of Chemical Engineering and Materials Science, University of Minnesota, Minneapolis, Minnesota, United States

\textsuperscript{19}School of Sustainable Chemical, Biological and Materials Engineering, University of Oklahoma, Norman, Oklahoma, United States

\textsuperscript{20}Data Science and Learning Division, Argonne National Laboratory, Lemont, Illinois, United States

\textsuperscript{21}School of Materials Science and Engineering, Georgia Institute of Technology, Atlanta, Georgia, United States

\textsuperscript{22}School of Chemistry and Biochemistry, Georgia Institute of Technology, Atlanta, Georgia, United States

\textsuperscript{23}Department of Chemical Engineering, University of Virginia, Charlottesville, Virginia, United States

\textsuperscript{24}Department of Chemical Engineering, Carnegie Mellon University, Pittsburgh, Pennsylvania, United States

\textsuperscript{25}Department of Chemical Engineering, Massachusetts Institute of Technology, Cambridge, Massachusetts, United States

\textsuperscript{26}Department of Chemistry, Massachusetts Institute of Technology, Cambridge, Massachusetts, United States

\textsuperscript{27}Department of Chemical and Biological Engineering, Colorado School of Mines, Golden, Colorado, United States

\textsuperscript{28}Aiiso Yufeng Li Family Department of Chemical and Nano Engineering, University of California San Diego, La Jolla, California, United States

\textsuperscript{29}Department of Chemistry and Biochemistry, University of California, Los Angeles, Los Angeles, California, United States

\textsuperscript{30}Department of Chemical and Environmental Engineering, University of California, Riverside, Riverside, California, United States

\textsuperscript{31}School of Chemical and Biomolecular Engineering, Georgia Institute of Technology, Atlanta, Georgia, United States

\textsuperscript{32}Standard Industries, New York, New York, United States

\textsuperscript{33}Department of Chemical and Biological Engineering, University of Wisconsin–Madison, Madison, Wisconsin, United States

\textsuperscript{34}Department of Materials Design and Innovation, University at Buffalo, Buffalo, New York, United States

\textsuperscript{35}Advanced Research Projects Agency–Energy (ARPA-E), U.S. Department of Energy, Washington, DC, United States

\textsuperscript{36}Department of Chemical and Sustainability Engineering, University of Rochester, Rochester, New York, United States

\textsuperscript{37}Chemical and Biological Sciences Division, Ames National Laboratory, Ames, Iowa, United States

\textsuperscript{38}Department of Chemical Engineering, The Pennsylvania State University, University Park, Pennsylvania, United States

\textsuperscript{39}Department of Chemistry, The Pennsylvania State University, University Park, Pennsylvania, United States

\textsuperscript{40}National Laboratory of the Rockies, Golden, Colorado, United States

\textsuperscript{41}Department of Chemistry and Biochemistry, Brigham Young University, Provo, Utah, United States

\textsuperscript{42}Energy Technologies and Systems Division, Lawrence Berkeley National Laboratory, Berkeley, California, United States

\textsuperscript{43}Department of Chemical and Biological Engineering, The University of Alabama, Tuscaloosa, Alabama, United States

\textsuperscript{44}SUNCAT Center for Interface Science and Catalysis, SLAC National Accelerator Laboratory, Menlo Park, California, United States

\textsuperscript{45}Center for Functional Nanomaterials, Brookhaven National Laboratory, Upton, New York, United States

\textsuperscript{46}Department of Chemical Engineering, Stanford University, Stanford, California, United States

\textsuperscript{47}Department of Chemistry, University of Virginia, Charlottesville, Virginia, United States

\endgroup

\section*{Abstract}
\phantomsection\addcontentsline{toc}{section}{Abstract}

Science advances by connecting observations to explanations and revisiting those connections as new evidence emerges. Yet the context needed to interpret and reuse scientific findings is unevenly preserved across publications, laboratory records, and data repositories. Herein, we introduce SCALE (Shared Concepts, Attributes, and Links with Evidence), a community-driven framework for evolving scientific knowledge, with catalysis as a testbed. SCALE employs a two-layer schema with a science kernel for general concepts, such as observations and claims, and a module for catalysis-specific vocabularies. SCALE uses this schema to organize scientific records into knowledge graphs that connect methodologies, experimental observations, computational predictions, and scientific claims, while preserving their context, provenance, and uncertainties. Building on existing ontologies and data resources, SCALE integrates three recurring tasks: developing the schema, organizing source information into structured records, and querying the resulting graphs. In this framework, AI agents prepare and evaluate proposed revisions in response to new scientific findings, laboratory needs, and community feedback, then implement changes after human approval. The repository brings together specifications, agent skills, and tools in versioned releases, supporting continued revision of the schema and curated records while keeping earlier interpretations traceable. SCALE helps researchers query scientific knowledge, identify sources of disagreement, generate hypotheses, and plan experiments.

\textbf{Keywords:} catalysis informatics, knowledge graphs, agentic AI, data infrastructure, FAIR principles

\section*{Main}
\phantomsection\addcontentsline{toc}{section}{Main}

Long before catalysis became a scientific discipline, knowledge of chemical transformations circulated through recipes, laboratory notes, and commentaries. Alchemical writings recorded materials, procedures, and interpretations, often using local terminology or coded language. The 17th-century notebooks of George Starkey and Robert Boyle, together with Isaac Newton’s surviving alchemical manuscripts, document attention to apparatus, preparation, and observation.\cite{r1,r2} These records illustrate an enduring challenge in science: evaluating and reusing a finding requires understanding what was done, what was observed, and how those observations were interpreted.

The emergence of catalysis brought previously scattered observations into a shared conceptual framework.\cite{r3} In the 19th century, Berzelius introduced a common terminology for catalytic phenomena, and Ostwald clarified catalytic action through the lens of reaction kinetics.\cite{r4} Langmuir’s adsorption studies\cite{r5} and the subsequent development of surface science connected measurable behavior to atomic structures and elementary processes.\cite{r6} Each advance changed not only how catalytic behavior was explained but also what researchers needed to record. Preparation recipes, characterization results, and mechanistic models capture complementary aspects of a catalytic system. Modern experimental and computational studies continue to expand this body of knowledge, but the growing volume and detail of their records make it increasingly difficult to preserve the relationships among hypotheses, methods, observations, and interpretations.

\section*{Scientific context as a foundation for reuse}
\phantomsection\addcontentsline{toc}{section}{Scientific context as a foundation for reuse}

To interpret and reuse findings in catalysis, researchers need to know which material was studied, how the results were obtained, and under what conditions. Nominal composition alone does not fully describe a catalyst sample, whose state under reaction conditions also depends on its preparation, activation, and exposure history. Community recommendations address catalyst synthesis and characterization,\cite{r7,r8,r9} testing and evaluation,\cite{r10,r11,r12,r13} and reporting.\cite{r14,r15,r16,r17} Even in well-documented studies, however, readers must often reconstruct this context from text, figures, supporting information, and separate data files. Structured records make reported information easier to compare and reuse, but they cannot recover unreported details or establish reproducibility on their own.

FAIR (Findability, Accessibility, Interoperability, and Reusability) principles emphasize data reuse by people and software,\cite{r18} while community analyses of catalysis data identify the contextual information needed to support that reuse.\cite{r19} The Transparent Reporting for Agentic Catalysis Enabled by Artificial Intelligence (TRACE-AI) community guidelines describe how to document workflows involving AI agents, linking scientific questions to reasoning, actions, and resulting claims.\cite{r20} SCALE (Shared Concepts, Attributes, and Links with Evidence) complements these efforts by maintaining shared definitions for describing records from different sources and linking those records to their scientific context and relevant evidence. This shared representation helps users trace a reported result to its source records (\textbf{Figure 1}) and assess which comparisons are justified, which contextual differences matter, and what additional information is needed for resolving competing hypotheses.

\section*{Connecting the catalysis data ecosystem}
\phantomsection\addcontentsline{toc}{section}{Connecting the catalysis data ecosystem}

Catalysis draws on established tools and resources for representing, organizing, and exchanging scientific data.\cite{r21} Controlled vocabularies such as Voc4Cat provide shared terms and definitions,\cite{r22} while ontologies such as OntoCAPE\cite{r23} and OntoKin formalize domain concepts and relationships.\cite{r24} Schemas specify how records are structured and checked for consistency. These functions are complementary and overlap in practice. The crystallographic information file (CIF), a standard for exchanging crystal structures, established a precedent for shared data definitions that can be expanded,\cite{r25} while LinkML supports schema development, validation, and translation across representation formats.\cite{r26} Data resources address different scientific needs: the Open Reaction Database organizes chemical reaction data,\cite{r27} Catalysis-Hub provides computed data for surface reactions,\cite{r28} NOMAD supports materials data management,\cite{r29} and ioChem-BD manages computational chemistry records.\cite{r30} Other efforts support access and discovery: OPTIMADE provides a common interface to independently operated materials databases,\cite{r31} and ChemDCAT-AP extends dataset catalog metadata with chemical context.\cite{r32} Experimental resources such as CatTestHub,\cite{r33} a benchmarking database of catalytic tests, complement computational datasets\cite{r34}\textsuperscript{,}\cite{r35} from the Open Catalyst Project. Energy Materials Network\cite{r36} data hubs provide another model for collaborative data sharing.

Together, these efforts represent a push for sharing and reusing catalysis data. Answering scientific questions across resources also requires reconciling differences in how materials, methods, observations, and interpretations are described. Comparisons also require information about sample identity, exposure history, and the evidence supporting mechanistic interpretations. Maintaining the definitions and relationships used to describe this context is an ongoing task. Existing approaches include community contributions to vocabularies\cite{r37} and methods for developing reusable ontology components.\cite{r23} Alongside efforts to maintain shared definitions, language models can assist with record curation, for example, by converting synthesis descriptions from the literature into structured procedures.\cite{r38,r39}\textsuperscript{,}\cite{r40} Organizing curated records in scientific knowledge graphs allows software agents to access the records and coordinate work between human and AI agents.\cite{r41,r42} SCALE draws on these complementary approaches to facilitate schema development, record curation, and querying across independently maintained workflows.

\section*{SCALE: a shared representation for catalysis knowledge}
\phantomsection\addcontentsline{toc}{section}{SCALE: a shared representation for catalysis knowledge}

SCALE organizes catalysis findings as records in knowledge graphs that follow a shared schema. Four complementary elements define this representation: concepts specify scientific categories and distinctions; attributes record properties of entities and relationships; links express relationships among entities; and evidence documents the basis for specific assertions. In a knowledge graph,\cite{r43} nodes represent entities such as material samples, experiments, observations, analyses, and claims. Attributes describe properties such as a sample’s composition or an observation’s value, unit, reported uncertainty, and measurement conditions. Links indicate, for example, that a sample was prepared according to a protocol, an observation was generated in an experiment, or a calculation predicted a catalyst property. Evidence records identify the sources, experimental or computational outputs, or documented inferences used to support or challenge an assertion. This organization connects observations, analyses, and claims while preserving their distinct scientific roles. Evidence links allow users to trace and examine the basis of an assertion but do not, by themselves, establish its correctness.

The schema combines a science kernel with a catalysis module (\textbf{Figure 1}). The kernel provides general distinctions involving identity, observations, claims, and provenance, with record types such as Source, Experiment, and Claim. The catalysis module adds the concepts, attributes, and contextual requirements needed to describe catalytic systems and processes; in the current schema, its record types include Catalyst, ActiveSite, and Material. Relationships can carry their own conditions and evidence, so a line between nodes may summarize a more detailed record. \textbf{Figure 1} distinguishes these definitions from the records that follow them. The schema specifies, for example, how an experiment can be linked to a catalyst, a catalyst to its components or proposed active sites, and a claim to relevant experiments and sources. In the schematic graph, these relationships connect a Cu/ZnO/Al₂O₃ catalyst, its characterization and activity test, and a claim assigning activity to Cu–Zn step sites.

The released methanol-synthesis graph (\textbf{Figure 2}) illustrates how this representation connects findings across sources. Records curated from 105 sources are connected through 261 shared records. For example, 33 sources reference the shared record for copper, and 86 reference the reaction of CO hydrogenation to methanol. Lazier’s 1930 patent,\cite{r44} for instance, contributes a test of a Cu–Zn catalyst prepared from oxalates, with its reported temperature (360 °C), pressure (290 atm), and methanol output (135 mL per hour per 100 mL of catalyst), each linked to the corresponding sentence in the source. Shared records connect this entry to the Cu–ZnO catalysts studied by Frolich and colleagues,\cite{r45} the Cu–CaF₂ catalysts described in a 1928 patent that specifies a feed free of sulfur and other poisons,\cite{r46} and the Cu–Zn–alumina catalysts tested by Kume and co-workers with CO₂ and H₂ in 1959.\cite{r47} Claims are recorded separately from measurements, preserving the distinction between reported results and the authors’ interpretations.

\begin{figure}[!tbp]
\centering
\includegraphics[width=\linewidth]{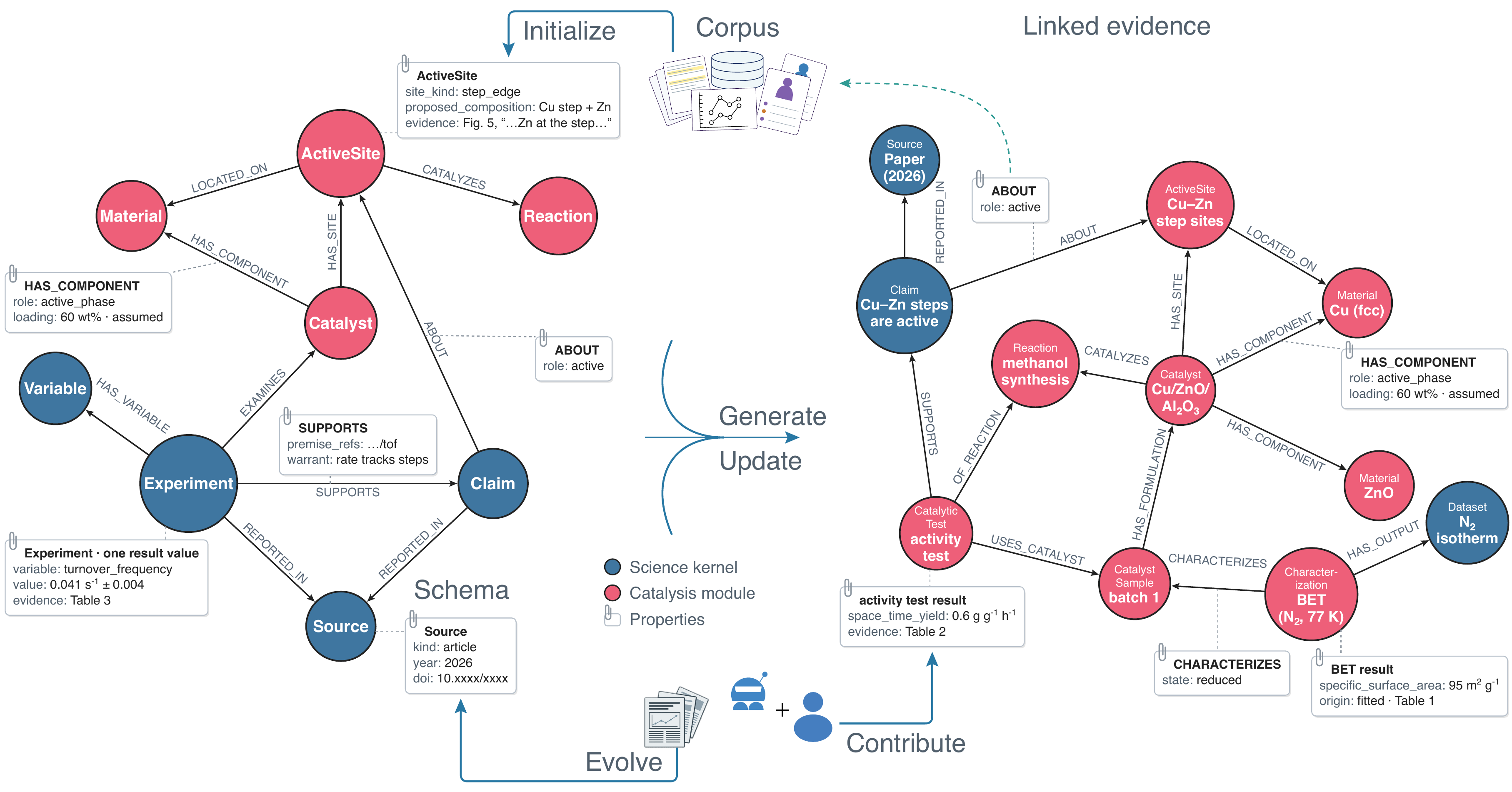}
\caption[]{\textbf{Overview of the SCALE framework for catalysis, illustrated with a schematic methanol-synthesis example. }Left: the schema defines record types and their permitted relationships. Blue types belong to the science kernel, which is shared across scientific domains; pink types belong to the catalysis module. Right: a knowledge graph contains records that follow the schema, illustrated here by a Cu/ZnO/Al₂O₃ catalyst, its components, a proposed active site, characterization and activity tests, and an associated claim. Property cards, indicated by paperclips, show attributes of records and links; the values are illustrative. A corpus of sources informs schema development, while records curated from those sources populate the graph. People and AI agents contribute records linked to their evidence, and gaps identified during curation or querying prompt proposals for schema revision.}
\end{figure}

SCALE stores records as JSON documents, defines the schema in YAML files, and exports graphs as bundles that include the schema they follow.\cite{r48} Scientific definitions remain separate from these storage and exchange formats and are mapped to established vocabularies where appropriate. Contextual attributes can be recorded using shared definitions even before corresponding ontology terms are available.

In SCALE, “shared” refers to community responsibility for definitions, practices, and revisions. Records may remain in private, team, institutional, or community-hosted collections, whose maintainers select sources and set access rules. Different scientific interpretations can coexist alongside the evidence relevant to each. Shared definitions support consistent use across workflows, while version histories and documented review track how records were assembled and revised. In practice, a laboratory can maintain a private graph in a separate, version-controlled data repository without uploading it to the public SCALE repository. Each document records its access level and identifies the schema it follows by a version number and a content digest—a fingerprint of the schema’s contents. Retained copies of earlier schemas allow existing records to be read under their original definitions as the shared schema evolves. Laboratories can apply the same migration rules used for public graphs locally and review the changes before adopting a new version. Private records can refer to public records by stable identifiers, and selected records can later be contributed, after clearance, through the community review process. When quoted text is withheld from shared graphs, SCALE retains the source reference, passage locator, and a text fingerprint. Users with a matching copy of the source text can recover and verify the corresponding passage.

The SCALE graph explorer provides access to these graphs without requiring software installation (\textbf{Figure 2}). It runs SCALE’s graph search and query tools locally in a web browser, with graph size constrained by the memory and computing resources available on the user’s machine. For the methanol-synthesis graph, the explorer displays the graph’s size, access level, and schema version. In the example shown, the graph uses 27 of the schema’s 57 record types and 45 of its 102 link types. Counts by record type show what the sources contribute, including claims, catalytic tests, and catalyst samples, together with the feeds, preparations, treatments, and characterizations that provide their context. From the same interface, users can search the evidence, ask natural-language questions through a selected language-model provider using their own API key, add sources for curation, and submit curated records for community review.

\begin{figure}[!tbp]
\centering
\includegraphics[width=\linewidth]{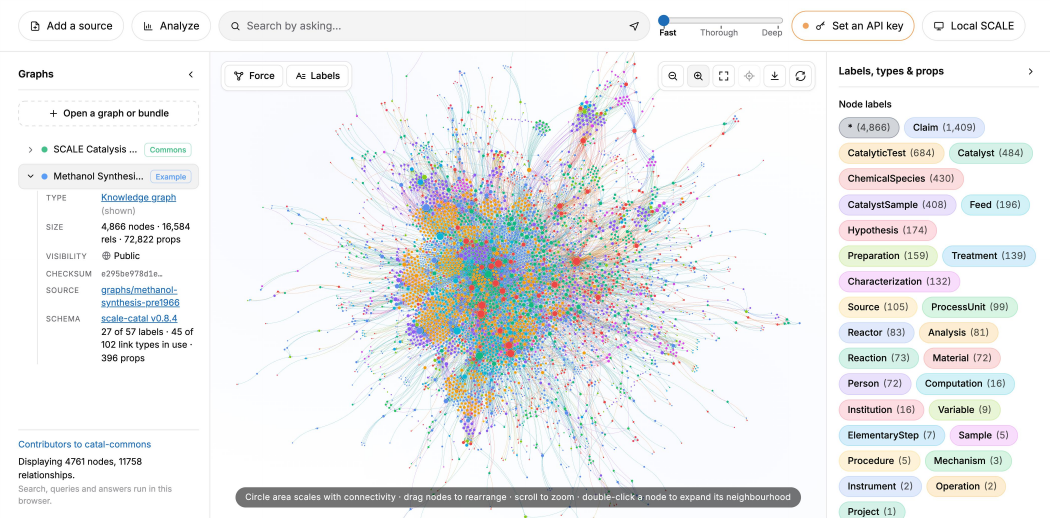}
\caption[]{\textbf{The SCALE graph explorer.} The explorer (\url{https://trace-ai-org.github.io/scale/}) provides a browser interface to SCALE knowledge graphs. The methanol-synthesis graph is shown with its metadata at left and record counts by type at right. The toolbar provides access to evidence search, natural-language questions using the user’s own language-model API key, source curation, and submission of curated records for community review.}
\end{figure}

\section*{Linking observations, models, and claims}
\phantomsection\addcontentsline{toc}{section}{Linking observations, models, and claims}

A SCALE knowledge graph connects physical measurements and computed results, including data supplied directly by laboratories, with the analyses, models, and interpretations used to understand them. An operando spectrum, a fitted parameter, a computed energy descriptor, and a proposed mechanism play distinct roles, but their value often depends on how they are connected. The knowledge graph links source artifacts to derived quantities, the analyses that produced them, and the claims based on them. Provenance documents where artifacts and assertions originated, how they were generated or transformed, and who or what was responsible.\cite{r49,r50} Computational databases support reuse of calculations,\cite{r51} AiiDA, a workflow manager for computational science, records computational provenance,\cite{r52} and RO-Crate packages research outputs with contextual metadata.\cite{r53} These approaches illustrate ways to preserve scientific context; participation in SCALE does not require prior use of these systems. Computed descriptors (e.g., formation energy) from resources such as JARVIS\cite{r54} and the Materials Project\cite{r55} can be linked to experimental claims through the modeled structure, calculation method, and stated range of applicability. Large arrays, images, and simulation trajectories can remain in repositories, with identifiers linking them to graph records and information for checking that retrieved content matches what was referenced. If an identifier changes or a repository goes out of service, this information allows a relocated copy to be verified. For example, Marcella and colleagues combined in situ X-ray absorption spectroscopy, coordination numbers inferred using neural networks, and microkinetic modeling to examine which Pd ensembles account for H₂–D₂ exchange in dilute Pd–Au catalysts.\cite{r56} SCALE could represent this evidence by linking spectra, measured rates, structural models, and elementary steps to catalyst treatments and conditions, while retaining the active-site assignment as a supported interpretation.

It is important that measurements reported in sources, authors’ interpretations, and hypotheses generated by AI agents remain distinguishable even when they concern the same catalyst. An active-site assignment is recorded as a claim under stated conditions, with links to evidence that supports or challenges it (\textbf{Figure 1}). Catalyst states inferred from indirect measurements remain interpretations with stated uncertainty; missing operating history remains unknown. Measurement uncertainty, the uncertainty of computed quantities (for example, from the choice of exchange-correlation functionals), and the strength of evidence supporting an interpretation are recorded separately. For neural-network potentials, model and data uncertainties provide complementary information.\cite{r57} Comparisons between catalysis experiment and theory require the modeled structure and environment (adsorbed ligand, solvent, or electrolyte), method, and sampling to be specified, together with the experimental state the model is intended to represent. A single optimized structure does not represent a disordered or reconstructing catalyst, and several models may remain consistent with the measurements.\cite{r58} Missing information requires similar care: “not curated” describes the state of reviewing a record, whereas “not reported” describes what the source contains; neither establishes that a quantity was “not measured”. A result below a detection limit, a measured zero, and missing information must remain distinct. The knowledge graphs can also retain informative negative results but cannot recover outcomes that were never reported or shared.\cite{r59} Contradictory claims can coexist with their sources, scope, and assumptions, allowing users to examine them without treating every linked statement as an established fact. Kinetic parameters and mechanistic assignments obtained by fitting models to data are a common case: many distinct parameter sets can reproduce the same observations. Recording which quantities a data set actually constrains, and which additional measurements would discriminate among the alternatives, would let the graph separate well-determined claims from those that are merely consistent with the evidence.

\section*{Agentic development of the shared representation}
\phantomsection\addcontentsline{toc}{section}{Agentic development of the shared representation}

SCALE connects schema development, source curation, and scientific querying across shared and local knowledge graphs. \textbf{Figure 3a} illustrates the underlying representation through a schema definition, a record, and a link. \textbf{Figure 3b} follows one contribution from a paper through validation and human review to an answer that cites record identifiers. Here, agentic development refers to workflows in which AI agents carry out successive steps of reasoning, tool use, and evaluation, producing outputs that researchers can review.\cite{r60} Each task can reveal gaps in the records or in the definitions used to organize them. A query may expose a missing relationship; curation may encounter a distinction that the schema cannot express; and a revised method may change the context needed to interpret an observation. A researcher or agent documents the gap in a change request, providing a concrete example, relevant source evidence, and an explanation of why it matters scientifically. The response distinguishes among information absent from the source, omissions or errors introduced during curation, and limitations of the schema. Source omissions are documented as missing information, curation errors call for record corrections, and schema revision is considered when a scientifically necessary distinction cannot otherwise be expressed.

\begin{figure}[!tbp]
\centering
\includegraphics[width=\linewidth]{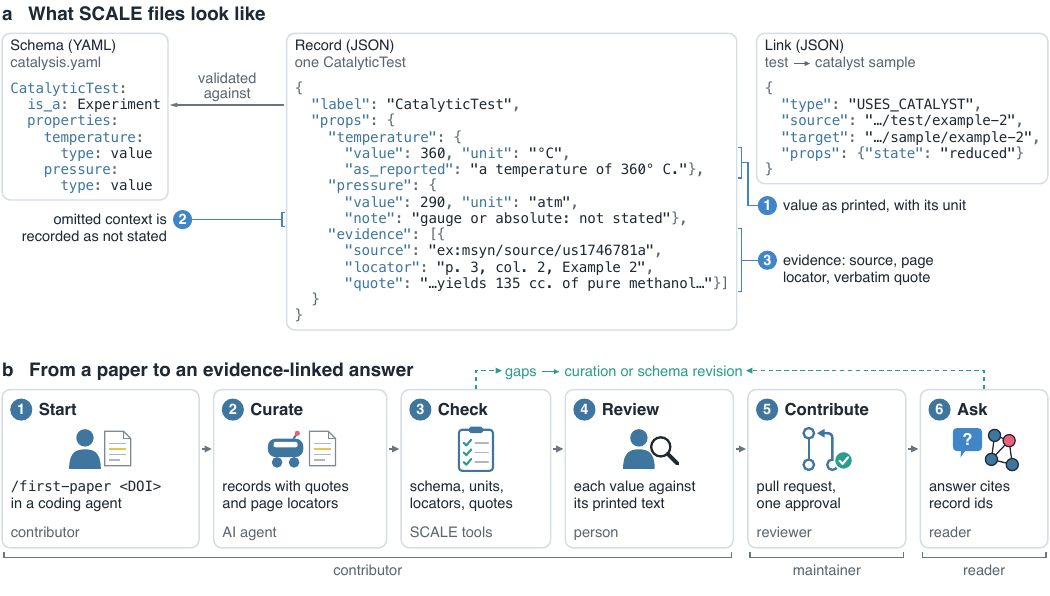}
\caption[]{\textbf{SCALE in practice. }(a) Examples of the underlying files: a schema definition (YAML) specifies a record type and its properties; a record (JSON) contains an excerpt from a catalytic test; and a link (JSON) connects the test to its catalyst sample. (b) An illustrative contribution workflow from a paper to an answer linked to evidence. A contributor initiates curation through a coding agent; the agent drafts records with source quotations and page locators; SCALE’s tools check schema compliance, units, locators, and quoted text; a contributor reviews extracted values against the cited source text; a reviewer evaluates and approves the pull request; and a reader receives answers that cite record identifiers. Gaps identified along the way prompt further curation or proposals for schema revision.}
\end{figure}

The curation workflow (\textbf{Figure 3b}) organizes reported information and supporting evidence from a defined collection of sources, including public-domain and in-copyright publications, into structured records using a specified version of the SCALE schema. The catalyst materials, reactions, and conditions covered by the collection are stated explicitly. An agent identifies entities described in each source, proposes relationships among them, and records the source evidence for each assertion. Source locators identify the relevant passage, figure, table, or data file. Reported values and units are retained and linked to any standardized forms, with transformations, inferred details, and assumptions explicitly recorded. The evidence available through a graph is limited to its curated sources, so access and coverage gaps are documented as possible sources of bias. Source licenses and access restrictions are recorded, and original wording is retained or shared only where permitted. When quotation text cannot be shared, the record retains the source, passage locator, and a fingerprint computed from the quotation. Readers with the corresponding source text can use this information and verify the passage. The schema defines the structure and meaning of records, while source evidence provides the basis for assessing their assertions.

Curation also requires scientific judgment beyond text extraction. Identical catalyst names may refer to samples prepared by different routes, while separate publications may report the same underlying measurement. When matching records that may refer to the same object, a process called entity resolution, curators document the evidence for each proposed match. Uncertain matches can remain unresolved, and repeated reports of a measurement are distinguished from independent observations. Validation checks identifiers, permitted relationships, required context, and compliance with explicitly encoded scientific constraints. Scientific assessment additionally examines whether the cited evidence and context justify the recorded interpretation. Missing information is recorded explicitly and flagged for review where necessary. Human reviewers examine disputed or consequential records and a sample of routine extractions; agreement between agents alone does not establish correctness. If the schema cannot express a scientifically necessary distinction, the curator documents the limitation and proposes a revision through the maintenance workflow. Each curation run uses a fixed schema version, while proposed schema changes are reviewed separately. Records remain associated with the version used for their curation and validation, preserving the basis for interpreting them after later revisions.

\section*{Scientific questions and evidence-linked answers}
\phantomsection\addcontentsline{toc}{section}{Scientific questions and evidence-linked answers}

The query workflow begins with a scientific question, such as which observations support or challenge an active-site assignment. Answering requires tracing claims to the relevant measurements and analyses. Representative questions can serve as competency questions, testing whether the schema expresses the necessary distinctions and whether the curated corpus contains the evidence needed to answer them. Related examples of scientific querying include OntoKin’s queries across reaction mechanisms\cite{r24} and AgentCAT’s natural-language exploration of knowledge graphs built from literature,\cite{r40} as well as language-model reasoning searches for catalyst design, such as Monte Carlo Thought Search\cite{r61} and ChemReasoner,\cite{r62} which couples LLM reasoning with quantum-chemical feedback.

In SCALE’s current implementation, an agent translates a natural-language question into one or more query plans. Each plan specifies the record types and links to traverse, filtering conditions, and fields to return, and can be recorded in a short YAML file. SCALE’s tools execute the plan deterministically against the selected graph and return matching records with their associated evidence (\textbf{Figure 4}). The agent then drafts an answer from the retrieved records, following a retrieval-augmented generation approach.\cite{r63} Answers retain links to the retrieved evidence, document any transformations performed during answering, and distinguish information reported by sources from newly introduced derivations, extrapolations, and hypotheses. Reviewing the results can reveal gaps in source coverage, curation, or representation, informing further curation or proposed schema revisions. The retrieved evidence can also help researchers refine scientific questions, hypotheses, and working models and identify calculations or experiments that could distinguish competing explanations.

\subsubsection*{Data quality assurance and evidence-preserving error correction}
\phantomsection\addcontentsline{toc}{subsubsection}{Data quality assurance and evidence-preserving error correction}

Evidence-linked answers depend on the quality of both the source data and the curated records. Experimental and computational datasets may contain transcription errors, inconsistent units, duplicate records, results assigned to the wrong samples, and calibration artifacts. Apparent violations of physical or chemical constraints also warrant review. Errors propagated into knowledge graphs or AI training datasets can distort inferred structure–property relationships and lead to unreliable recommendations.

We propose a quality assurance process that combines automated validation, checks of physical and chemical consistency, statistical screening for unusual results, and expert review. These checks identify records for examination; determining whether a discrepancy reflects an error, a difference in conditions, or previously unrecognized catalytic behavior requires assessment of the evidence and scientific context. Original records should be preserved unchanged, with corrections recorded as separately linked versions. Corrections, decisions to exclude data from particular analyses or datasets, and revised interpretations should each retain links to the original records, version histories, supporting evidence, and reasons for the decision. This would allow users to distinguish verified errors, unresolved quality concerns, and changes in scientific interpretation while tracing the basis for each revision.

\section*{Methanol synthesis: catalyst design from historical evidence}
\phantomsection\addcontentsline{toc}{section}{Methanol synthesis: catalyst design from historical evidence}

Methanol synthesis provides a retrospective illustration of how SCALE can organize and query historical evidence to develop proposals for catalyst testing. The queries use only sources published or publicly disclosed before 1 January 1966, the year Imperial Chemical Industries (ICI) commercialized its low-temperature, low-pressure methanol synthesis process using a Cu/ZnO/Al₂O₃ (CZA) catalyst.\cite{r64} This cutoff defines the public evidence admitted to the example and does not imply that industrial researchers lacked additional unpublished knowledge. The released graph contains records curated from all 105 sources in the defined collection: 54 journal articles, 39 patents, and 12 theses or reports dated 1923–1965. The source-rights metadata classify 55 sources as public domain in the United States and 50 as remaining in copyright. The example asks how evidence about catalyst composition, preparation, feed purification, and reaction conditions can motivate experiments targeting methanol synthesis at lower temperature and pressure. The questions in \textbf{Figure 4} are reproduced verbatim from stored query plans. Section S4 of the Supporting Information provides the complete plans, representative returned rows, and their evidence. Readers can rerun the plans against the released graph, which is also available through the SCALE graph explorer (\textbf{Figure 2)}.

\begin{figure}[!tbp]
\centering
\includegraphics[width=\linewidth]{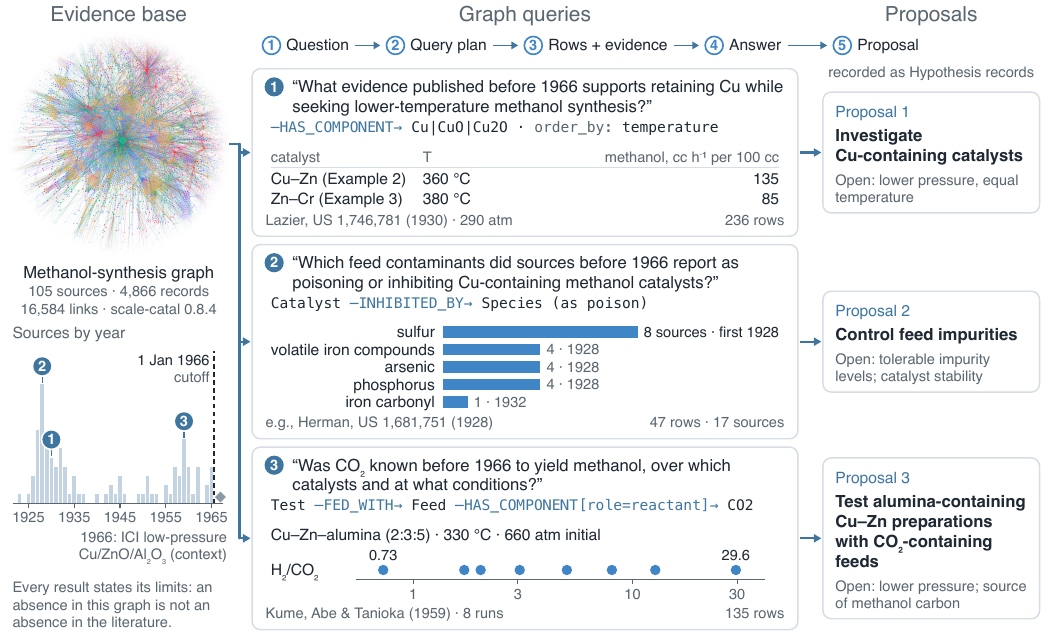}
\caption[]{\textbf{Evidence-linked queries and research proposals for methanol synthesis. }The released knowledge graph contains 4,866 records and 16,584 links curated from 105 sources in the defined collection. Each example pairs a scientific question with a stored query plan that SCALE’s tools execute against the graph. Returned rows identify their sources and page locators. In this release, evidence includes verbatim quotations for public-domain sources and quotation fingerprints for sources whose text is withheld. Three illustrative queries motivate proposals to (1) investigate Cu-containing catalysts, (2) control feed impurities, and (3) test alumina-containing Cu–Zn preparations with CO\textsubscript{2}-containing feeds. The proposed tests and their underlying hypotheses are linked to the records that motivate them, with open questions concerning performance at lower pressure, impurity tolerance, and the source of methanol carbon. The 1966 ICI commercialization of CZA is shown as historical context and is excluded from the evidence used to answer the queries.}
\end{figure}

The first query (\textbf{Figure 4}) asks what evidence published before 1966 supports retaining Cu while seeking lower-temperature methanol synthesis. Frolich and colleagues investigated Cu–Zn catalysts in 1928.\cite{r45} Lazier’s 1930 patent reports a Cu–Zn catalyst producing 135 mL of methanol per hour per 100 mL of catalyst at 360 °C, compared with 85 mL on the same basis for a Zn–Cr oxide catalyst at 380 °C. Both examples used an H₂:CO volume ratio of 2:1 at 290 atm, with a feed flow of 1,000 L per hour measured under the patent’s stated ordinary conditions.\cite{r44} These observations motivate further investigation of Cu-containing preparations. However, differences in preparation and test temperature prevent the reported outputs from establishing a ranking of intrinsic activity, and performance at lower pressure would require additional tests.

The second query asks which feed contaminants were reported before 1966 as poisoning or inhibiting Cu-containing methanol synthesis catalysts. U.S. patent 1,681,751, published in 1928, recommended feed gases substantially free of sulfur, volatile iron compounds, and other poisons for methanol synthesis over Cu-containing catalysts.\cite{r46} Related process evidence appears in German patent DE462837C, also published in 1928, which identified sulfur compounds and volatile iron compounds, particularly iron carbonyl, as harmful impurities in methanol and other oxygenate synthesis and described their removal.\cite{r65} ICI’s U.S. patent 3,063,936, granted in 1962, described naphtha pretreatment using acid, metal oxides, or both, followed by hydrodesulfurization and hydrogen sulfide absorption with materials including ZnO. It explicitly connected this purification to subsequent steam reforming for methanol synthesis-gas production.\cite{r66} These records connect reports of impurity sensitivity with documented purification methods and motivate tests of Cu-containing catalysts under controlled feed purity.

The third query asks whether CO₂ was known before 1966 to yield methanol and, if so, over which catalysts and under what conditions. Kume, Abe, and Tanioka reported methanol formation from CO₂ and H₂ over Cu–Zn–alumina preparations in 1959. Their experiments included a feed-ratio series at 330 °C and an initial pressure of 660 atm.\cite{r47} These observations motivate tests of alumina-containing Cu–Zn preparations with CO₂-containing feeds. They leave open whether a suitable preparation could sustain performance at lower pressure and which carbon oxide supplies methanol carbon when CO and CO₂ are both present. Interpreting the report therefore requires retaining the connection between each methanol-formation observation and its reported catalyst preparation, feed, and experimental conditions.

The example illustrates how SCALE connects reported observations to hypotheses and proposed tests. An answer to the first query links Lazier’s patent, the Cu–Zn preparation, the experiment at 360 °C and 290 atm, and the methanol-output observation. A hypothesis concerning performance at lower pressure is recorded separately and linked to the observations that motivate testing it. Gaps in extracted evidence prompt further curation, while limitations in what the schema can express prompt review of its definitions. Public-disclosure dates are recorded separately from patent filing and priority dates, allowing readers to check which sources were publicly available before the cutoff. The released source index and query plans make the evidential basis and historical scope of each answer available for examination.

\section*{Versioned specifications, skills, and tools}
\phantomsection\addcontentsline{toc}{section}{Versioned specifications, skills, and tools}

To make the development and use of the shared representation traceable, the repository organizes its scientific specifications, agent skills, tools, and supporting documentation. The science kernel and catalysis module define concepts and record requirements, including sample identity, preparation, reaction conditions, and measurement uncertainty. Mappings connect SCALE terms to external vocabularies. Agent skills, or reusable task instructions, describe how to propose schema changes, curate sources, and query the graph. Each skill specifies its inputs, permitted tools, required outputs, validation steps, and conditions for human review. Supporting tools execute the specified operations and checks, while run records document the versions, inputs, and outputs actually used. This separation supports adaptation across model providers and agent platforms while retaining a traceable account of each run.

In the proposed workflow, an agent responds to a reported problem by submitting a pull request: a set of proposed changes for review, accompanied by supporting evidence, tests, and documentation. Automated checks test stated constraints and expected behavior, while human reviewers assess the scientific meaning and consequences of the proposal. Approved changes are included in an archived release with a version label. Curated records contributed to the community graph, the Catalysis Commons, undergo validation and human review through the contribution workflow. The treatment of source quotations follows the recorded rights and sharing conditions for each source (\textbf{Figure 5a,b}).

The current implementation supports record validation, agent-assisted curation of individual sources, evidence-linked querying, graph export, and upgrades to newer schema versions. Release notes and migration reports should explain changes to record structure, their implications for interpretation and query behavior, and any additional curation or review needed. They should also specify compatibility requirements and the steps required to adopt the new release. Each run records the exact release and component versions it uses, and an ongoing workflow adopts a new release for subsequent runs through an explicit, recorded decision.

\begin{figure}[!tbp]
\centering
\includegraphics[width=\linewidth]{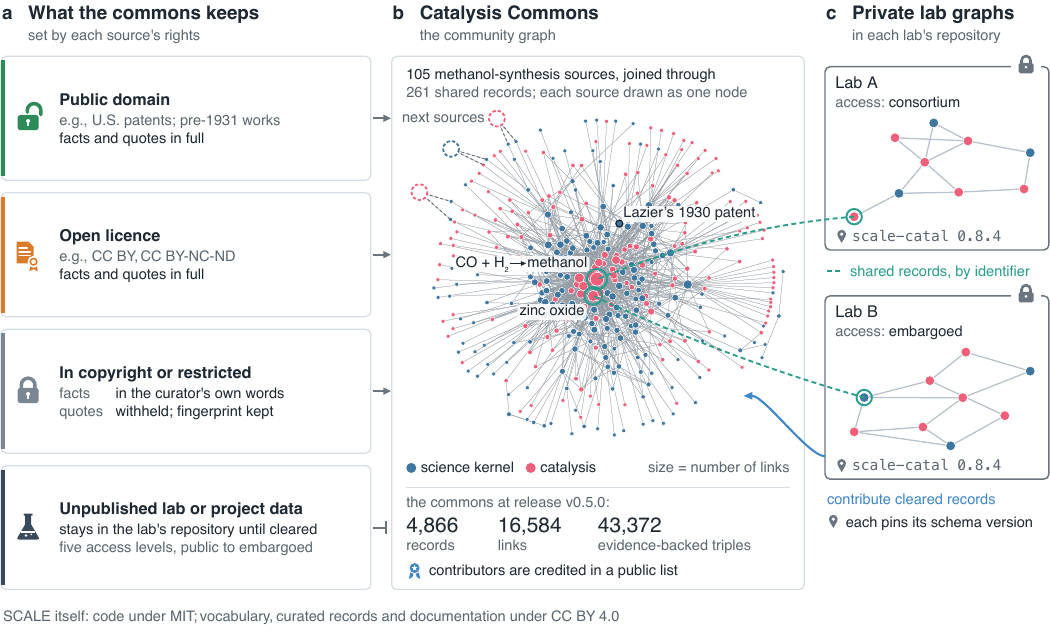}
\caption[]{\textbf{Source rights, the Catalysis Commons, and private graphs. }(a) Source rights govern how supporting text is shared. Public-domain and openly licensed sources keep facts and verbatim quotations in full. For sources in copyright or with restricted access, facts are recorded in the curator’s own words and each quotation only as a SHA-256 fingerprint, which anyone holding the source can use to restore and verify it. Laboratory and project data remain in their maintainers’ repositories under declared access categories until cleared for contribution. (b) The Catalysis Commons grows through reviewed contributions. At release v0.5.0, it holds the records of the 105 methanol-synthesis sources (4,866 records, 16,584 links, and 43,372 evidence-backed triples), drawn here with each source as one node joined to the shared records, such as chemical species and reactions, that its records link to. The triple count includes statements about relationships and reported attribute values with associated evidence. Dashed circles indicate planned source additions, and contributors are credited in a public list. (c) Private laboratory graphs remain in separately maintained repositories, declare their access level, retain the schema version they follow, and refer to shared records through stable identifiers. They can be contributed to the commons after clearance through a reviewed pull request.}
\end{figure}

\section*{Preserving scientific meaning across revisions}
\phantomsection\addcontentsline{toc}{section}{Preserving scientific meaning across revisions}

Earlier records must remain interpretable as scientific definitions and interpretations evolve. SCALE retains stable concept identifiers together with the definitions associated with each schema version, marking superseded definitions and linking them to their replacements. Rules for converting records between schema versions document the intended correspondence between representations, any additional context required, and potential information loss. Earlier record versions remain available, and converted records retain links to their predecessors and the transformations applied. Conversions that require unavailable context remain unresolved, with the missing information documented. This approach draws on CIF’s emphasis on preserving the meaning of established data names as scientific dictionaries expand.\cite{r25} Changes in evidence need not change the schema: a corrected publication or a conflicting experimental result may alter the support for a claim while leaving the concepts used to represent it unchanged. The graph can record these developments while keeping earlier analyses linked to the corpus snapshots and schema versions on which they were based.

Each analysis record must identify the SCALE release, the versioned source collection and graph snapshot used, the query plans executed, and any interpretations introduced with agent assistance. This follows TRACE-AI’s emphasis on traceable workflow reporting.\cite{r20} Tool and model versions, run settings, retrieved evidence, and generated answers should also be retained. These records support inspection and, where feasible, rerunning queries and agent workflows. Regenerated agent outputs may nevertheless differ because of stochastic behavior or changes to external services. Before acceptance, each release should be tested against fixed reference records and competency questions, with expected results specified for the relevant schema and corpus versions. Tests should check that identifiers resolve to the intended records or versioned definitions, derivations remain traceable, and evidence references remain associated with the correct assertions. When new scientific distinctions intentionally change query results, release notes should identify the affected cases, explain the changes, and document the corresponding revisions to test expectations.

\section*{Community governance and framework evaluation}
\phantomsection\addcontentsline{toc}{section}{Community governance and framework evaluation}

We propose community stewardship of the shared schema, with human reviewers responsible for scientific approval of changes. Contributors can identify gaps, provide examples linked to sources, curate evidence, or help maintain a module without assuming responsibility for the entire framework. Module maintainers assess compatibility and readiness for release, while scientific reviewers evaluate the justification for and consequences of substantive changes proposed by contributors or agents. Decision records document the alternatives considered, unresolved objections, and reasons for accepting, revising, or rejecting a proposal. Disagreements about scientific interpretations can remain represented as competing claims, each with its scope, assumptions, and supporting evidence.

Laboratories can map local records to shared concepts and contribute selected records and links where sharing is permitted (\textbf{Figure 5c}), together with schema versions, provenance, and validation records. They retain control over local storage and access and can participate through shared definitions and mappings while keeping proprietary or restricted records within their own systems. Future integrations could allow independently maintained SCALE systems to exchange permitted records with one another and with self-driving laboratories. Federated learning could support another form of collaboration through joint model training while the underlying datasets remain at participating sites.\cite{r67,r68} Coordination across participating communities could draw on FAIRsharing’s precedent for connecting standards, repositories, and policies.\cite{r69}

Framework evaluation should assess the accuracy and completeness of curated records, the correctness and evidential support of generated answers, and the preservation of scientific meaning across revisions. Comparisons with retrieval directly from the same source collection should test whether SCALE helps researchers make justified comparisons and recognize uncertainty, conflicting evidence, and missing context. Expert assessment should also examine whether proposed experiments can distinguish competing interpretations or address identified gaps. The effort required to curate sources, review contributions, correct errors, and adopt revised definitions should be recorded alongside these scientific outcomes.

\section*{A living corpus for catalysis}
\phantomsection\addcontentsline{toc}{section}{A living corpus for catalysis}

SCALE treats the maintenance of scientific records and the definitions used to organize them as a continuing part of scientific practice. The knowledge graphs are currently used mainly to organize evidence and answer evidence-linked queries, but they are also intended as a foundation for learning from the literature. Because records carry typed links, units, conditions, and uncertainties, exported graphs can serve as training data for machine-learning methods that operate directly on graphs. Graph neural networks and knowledge-graph embeddings can predict missing links, such as untested combinations of catalysts, promoters, and reactions,\cite{r70} analogous to the prediction of functional materials from relationships latent in the scientific literature.\cite{r71} Relationships between catalyst properties and performance can be learned from records that meet stated requirements, and Bayesian optimization or active learning can use the gaps and uncertainties recorded in the graph to prioritize the experiments expected to be most informative.\cite{r72} These applications are not yet implemented. They will require the safeguards described above, including assigning records from the same source to the same data split, retaining the context that limits comparison, and recording model predictions as hypotheses rather than as evidence.

We envision SCALE as a shared scientific memory for catalysis, connecting findings across laboratories and generations so that researchers can test competing explanations, pursue questions beyond the scope of any single study, and guide new experiments. Realizing this vision will be demanding. Incomplete records, conflicting interpretations, and evolving scientific concepts will require careful judgment, sustained curation, and continued support for the people maintaining the framework. We invite researchers, laboratories, and data resource maintainers to build this resource together by contributing evidence, connecting local records to shared definitions, or testing SCALE on questions from their own work. Gaps and disagreements can help set priorities for further research and improvement. Through this collective effort, SCALE can become an enduring foundation for scientific discovery: one that grows with new findings while preserving the evidence and context needed to question and reinterpret earlier observations.

\section*{Data and Software Availability}
\phantomsection\addcontentsline{toc}{section}{Data and Software Availability}

The SCALE schema specification (science kernel and catalysis module), agent skills, tools, source-linked example records, synthetic fixtures, documentation, and tests are available, with archived, versioned releases, in a public GitHub repository, \url{https://github.com/trace-ai-org/scale}. The methanol-synthesis graph, with every record curated from all 105 sources, and its query plans are included. For the 55 sources in the public domain in the United States, quotations are kept in full; the repository does not redistribute the PDF or page text of any source, but the corpus manifest identifies each source and the SHA-256 digest of the PDF that was curated, so that the curation can be checked against the same files; for the 50 sources in copyright, the graph keeps the curated records, source references, and page locators, and each quotation only as a SHA-256 fingerprint and its length. The plans used in \textbf{Figure 4} are listed in full in the Supporting Information. The graph explorer is available at \url{https://trace-ai-org.github.io/scale/}. The analyses reported here use release v0.5.0 (11 December 2026; schema version 0.8.4).

\section*{Supporting Information}
\phantomsection\addcontentsline{toc}{section}{Supporting Information}

The Supporting Information, appended to this preprint after the References, covers SCALE release v0.5.0 and the implementation status of its capabilities; a step-by-step guide to the SCALE graph explorer, with screenshots; routes and checks for contributing a paper; the methanol-synthesis corpus, the full query plans for \textbf{Figure 4}, and the returned rows with their evidence; and examples of automated validation.

\subsection*{Author Contributions}
\phantomsection\addcontentsline{toc}{subsection}{Author Contributions}

H.X. conceived SCALE and led its development. R.D. and T.M. contributed to the methodology, software, data curation, and figures. The scope, requirements, and governance of the framework were refined through discussions with all co-authors, who contributed perspectives from experimental, computational, data-science, and industrial catalysis research and reviewed the manuscript. CRediT contributions: H.X.: Conceptualization, Methodology, Software, Data curation, Resources, Funding acquisition, Project administration, Supervision, Writing – original draft, Writing – review \& editing. R.D.: Methodology, Software, Data curation, Writing – review \& editing. T.M.: Methodology, Software, Visualization, Writing – review \& editing. Cong L.: Conceptualization, Software, Validation, Writing – review \& editing. S.C.: Software, Validation, Writing – review \& editing. All other authors: Writing – review \& editing. All authors approved the final version of the manuscript.

\subsection*{Competing Interests}
\phantomsection\addcontentsline{toc}{subsection}{Competing Interests}

H.X. and M.D.P. are co-founders of Alchemic AI, Inc., and hold equity in the company. The remaining authors declare no competing interests.

\subsection*{Disclosure of Generative AI Use}
\phantomsection\addcontentsline{toc}{subsection}{Disclosure of Generative AI Use}

During the preparation of this work, the authors used AI tools, including Claude (Anthropic; Claude Opus 5.5 and Claude Sonnet 5.5), to assist with data curation, software development, figure preparation, and language editing. The authors reviewed and edited all AI-assisted content and will take full responsibility for the content of this article.

\subsection*{Acknowledgement}
\phantomsection\addcontentsline{toc}{subsection}{Acknowledgement}

H.X. and J.P. acknowledge support from the U.S. Department of Energy, Office of Science, Office of Basic Energy Sciences, as part of the Genesis Mission National Science and Technology Challenges under Award Number DE-SC0026706. H.X. acknowledges financial support from the U.S. Department of Energy, Office of Basic Energy Sciences, under Contract  No. DE-SC0023323. M.D.P. and H.X. acknowledge support from the Advanced Research Projects Agency–Energy (ARPA-E), U.S. Department of Energy, under the CATALCHEM-E program with Award Number DE-AR2187. K.T.W. acknowledges support from the U.S. Department of Energy, Office of Science, Office of Basic Energy Sciences, Chemical Sciences, Geosciences, and Biosciences Division, Catalysis Science Program to the SUNCAT Center for Interface Science and Catalysis. H.X., T.M., and R.D. acknowledge support from Anthropic’s AI for Science program through cloud credits for Claude. M.D. and Cong L. acknowledge support from the U.S. Department of Energy, Office of Science, Office of Basic Energy Sciences, Division of Chemical Sciences, Geosciences and Biosciences, Catalysis Science Program under contract No. DE-AC02-06CH11357. R.M.R., A.J.M. and A.I.F. acknowledge the U.S. DOE Genesis Mission grant DE-SC0026638. R.F. acknowledges support from the U.S. Department of Energy, Office of Critical Minerals and Energy Innovation (CMEI), Industrial Technologies Office (ITO) Next Generation R\&D Project DE-FOA-0002997-2008 under Idaho Operations Office contract number DE-AC0705ID14517. J.A.G. acknowledges support from the U.S. Department of Energy, Office of Science, Office of Basic Energy Sciences, Catalysis Science Program under Award Number DE-SC0026050. Z.Z. acknowledges support from the Department of Chemical Engineering at Stanford University.

\clearpage
\setcounter{page}{1}
\renewcommand{\thepage}{S\arabic{page}}
\setcounter{figure}{0}\renewcommand{\thefigure}{S\arabic{figure}}
\setcounter{table}{0}\renewcommand{\thetable}{S\arabic{table}}
\pdfbookmark[0]{Supporting Information}{si}

\begin{center}
{\Large \textbf{Supporting Information}\par}
\end{center}

\begin{center}
{\large \textbf{SCALE Catalysis: A Community Framework for Evolving Knowledge}\par}
\end{center}

\begin{center}
Hongliang Xin*, Frederick G. Baddour, Elizabeth J. Biddinger, Juliana S. A. Carneiro, Fanglin Che, Kamal Choudhary, Sutanay Choudhury*, Phillip Christopher*, Massimiliano Delferro, Raúl Díaz, Rui Ding, Anatoly I. Frenkel, Rebecca Fushimi, Joseph A. Gauthier*, Bryan R. Goldsmith*, Rajamani Gounder, Lars C. Grabow, G. T. Kasun Kalhara Gunasooriya, Tanjin He, Guoxiang Hu*, Ayman M. Karim, John R. Kitchin, Heather J. Kulik*, Stephanie Kwon, Jaehyung Lee, Wan-Lu Li, Suljo Linic, Chong Liu, Cong Liu*, Fudong Liu, Andrew J. Medford, Tianyou Mou*, Sukrit Mukhopadhyay*, Mariefel V. Olarte, Joel A. Paulson*, Jiayu Peng*, Cory Phillips, Marc D. Porosoff, Long Qi, Robert M. Rioux, Joshua A. Schaidle, Marcel Schreier*, Yuyan Shao, Wendy J. Shaw, Kara J. Stowers, Ji Su, Tibor Szilvási, Johannes Voss, Kirsten T. Winther, Qin Wu, Victor M. Zavala, Zisheng Zhang, Huiyuan Zhu
\end{center}

* Corresponding authors. Email: \href{mailto:hxin@vt.edu}{\nolinkurl{hxin@vt.edu}} (H.X.), \href{mailto:pchristopher@ucsb.edu}{\nolinkurl{pchristopher@ucsb.edu}} (P.C.), \href{mailto:sutanay.choudhury@pnnl.gov}{\nolinkurl{sutanay.choudhury@pnnl.gov}} (S.C.), \href{mailto:joe.gauthier@ttu.edu}{\nolinkurl{joe.gauthier@ttu.edu}} (J.A.G.), \href{mailto:bgoldsm@umich.edu}{\nolinkurl{bgoldsm@umich.edu}} (B.R.G.), \href{mailto:emma.hu@mse.gatech.edu}{\nolinkurl{emma.hu@mse.gatech.edu}} (G.H.), \href{mailto:hjkulik@mit.edu}{\nolinkurl{hjkulik@mit.edu}} (H.J.K.), \href{mailto:congliu@anl.gov}{\nolinkurl{congliu@anl.gov}} (Cong L.), \href{mailto:tianyou@vt.edu}{\nolinkurl{tianyou@vt.edu}} (T.M.), \href{mailto:sukrit.mukhopadhyay@standardindustries.com}{\nolinkurl{sukrit.mukhopadhyay@standardindustries.com}} (S.M.), \href{mailto:joel.paulson@wisc.edu}{\nolinkurl{joel.paulson@wisc.edu}} (J.A.P.), \href{mailto:jypeng@buffalo.edu}{\nolinkurl{jypeng@buffalo.edu}} (J.P.), \href{mailto:mschreier2@wisc.edu}{\nolinkurl{mschreier2@wisc.edu}} (M.S.).

\textit{Author affiliations are listed in the main text.}

\textbf{Contents}

S1. SCALE release v0.5.0 and implementation status (Tables S1 and S2)

S2. Using the SCALE graph explorer (Figures S1–S3)

S3. Contributing a paper (Tables S3 and S4; Box S1)

S4. Methanol-synthesis case study: corpus, query plans, and returned evidence (Tables S5–S8; Listings S1–S3)

S5. Automated validation and human checks (Table S9)

All results in Sections S4 and S5 were obtained with SCALE release v0.5.0 (schema scale-catal 0.8.4) on 11 December 2026. Commands can be rerun from a clone of \url{https://github.com/trace-ai-org/scale} at tag v0.5.0.

\clearpage

\section*{S1. SCALE Release v0.5.0 and Implementation Status}
\phantomsection\addcontentsline{toc}{section}{S1. SCALE Release v0.5.0 and Implementation Status}

The analyses in the main text use SCALE release v0.5.0, published on 11 December 2026, which pins the schema at scale-catal 0.8.4. Table S1 summarizes how to obtain and run it. Table S2 condenses the repository’s implementation-status inventory (\texttt{docs/\allowbreak{}implementation-{}\allowbreak{}status.\allowbreak{}md}), which is generated from a machine-readable file; an automated test checks that every capability listed as implemented cites tests that exist in the repository. In Table S2, \textit{implemented} capabilities are executable and covered by automated tests; \textit{model-assisted} capabilities run end to end, but at least one step is performed by a language model supplied by the user, and their outputs are checked by the deterministic tools and by people; \textit{planned} capabilities are described in the documentation but not yet implemented.

\begin{small}
\begin{longtable}{@{}>{\raggedright\arraybackslash}p{\dimexpr 0.214\linewidth-2\tabcolsep\relax}>{\raggedright\arraybackslash}p{\dimexpr 0.786\linewidth-2\tabcolsep\relax}@{}}
\caption{\textbf{SCALE Release Used in This Work}}\\
\toprule
\textbf{Item} & \textbf{Value} \\
\midrule
\endfirsthead
\multicolumn{2}{@{}l}{\textit{Table S1 (continued)}}\\
\toprule
\textbf{Item} & \textbf{Value} \\
\midrule
\endhead
\bottomrule
\endlastfoot
Repository & \url{https://github.com/trace-ai-org/scale} (the address \url{https://github.com/hlxin/scale} redirects to it) \\
Release & v0.5.0, 11 December 2026; previous releases v0.4.0 (24 November 2026) and v0.3.0 (29 October 2026) \\
Schema & scale-catal 0.8.4, identified by the SHA-256 digest of its specification (7e479bc0027e13117e520695aa9cef4b5d141c8f6e3c4e8f787e4fd115dec026); the science kernel and the catalysis module share one version number, and every earlier version is frozen and identified by its own digest. Version 0.8.4 is additive (no migration): it lets a value cite the cell of a data table that holds it and lets a Dataset record describe its table (columns, units, and primary key) \\
Software & Python package scale-catal 0.5.0 (command scale). Run without installing: uvx scale-catal@0.5.0 …; install: pip install git+\url{https://github.com/trace-ai-org/scale@v0.5.0} \\
AI-agent access & Model Context Protocol server (\texttt{scale mcp}; for example, \texttt{claude mcp add scale -{}\allowbreak{}-{}\allowbreak{} scale mcp}); agent skills installed with \texttt{scale skills install \textless{}folder\textgreater{}} \\
Agent skills (12) & index-sources, fetch-corpus, curate-corpus, query-graph, map-coverage, scan-conflicts, export-graph, evolve-schema, triage-feedback, first-paper, upgrade-curation, add-source \\
Graph explorer & \url{https://trace-ai-org.github.io/scale/} (runs SCALE’s code in the browser through Pyodide; no installation) \\
Curated graphs & Methanol synthesis before 1966: all 105 in-scope sources (55 in the U.S. public domain, 50 in copyright), 4,866 records, 16,584 links; follows schema 0.8.4 (upgraded from 0.8.2 with every record and link unchanged). Catalysis Commons: the community graph, grown one source at a time through reviewed pull requests; on 1 December 2026 it was seeded with the 105 sources of the methanol-synthesis graph, with every quotation withheld until the rights of each source are reviewed \\
Licences & Code: MIT. Vocabulary, curated records, and documentation: CC BY 4.0. Quotations from sources in copyright without an open licence are withheld and kept as SHA-256 checksums with their lengths \\
\end{longtable}
\end{small}

\begin{small}
\begin{longtable}{@{}>{\raggedright\arraybackslash}p{\dimexpr 0.487\linewidth-2\tabcolsep\relax}>{\raggedright\arraybackslash}p{\dimexpr 0.310\linewidth-2\tabcolsep\relax}>{\raggedright\arraybackslash}p{\dimexpr 0.203\linewidth-2\tabcolsep\relax}@{}}
\caption{\textbf{Implementation Status of SCALE Capabilities at Release v0.5.0}}\\
\toprule
\textbf{Capability} & \textbf{Where (folder or command)} & \textbf{Status} \\
\midrule
\endfirsthead
\multicolumn{3}{@{}l}{\textit{Table S2 (continued)}}\\
\toprule
\textbf{Capability} & \textbf{Where (folder or command)} & \textbf{Status} \\
\midrule
\endhead
\bottomrule
\endlastfoot
Two-layer schema (science kernel and catalysis module) written in YAML; one version number (0.8.4); frozen earlier versions & \texttt{core/\allowbreak{}}, \texttt{domain/\allowbreak{}}; \texttt{scale domains check} & Implemented \\
One data format: JSON documents (node-link), each naming the schema version it follows & \texttt{graphs/\allowbreak{}, domain/\allowbreak{}examples/\allowbreak{}} & Implemented \\
Quantity contracts: each value carries a unit of the right physical dimension; queries compare values only in compatible units & schema; \texttt{scale graph validate} & Implemented \\
Verbatim evidence: each statement cites a source, a locator, and a quotation found in the source text & \texttt{scale graph validate -{}\allowbreak{}-{}\allowbreak{}source-{}\allowbreak{}text} & Implemented \\
Value-to-evidence check: each number compared with its printed text and the quotations it cites & \texttt{scale review values} & Implemented \\
A person’s check of key values against the original, kept apart from machine validation: a value counts as reviewed only when a complete check by a person agrees with the record & \texttt{scale review values -{}\allowbreak{}-{}\allowbreak{}checks, -{}\allowbreak{}-{}\allowbreak{}key, -{}\allowbreak{}-{}\allowbreak{}strict} & Implemented \\
Curation of a source folder in code: records, links, and values written as calls, with evidence cited by sentence and table cells read from the document map; every mistake is listed and nothing is written until it is fixed & \texttt{scale.\allowbreak{}build.\allowbreak{}Builder} & Implemented \\
Document map of each source: every figure and table listed (scanned pages included), with powers of ten printed in column headers; warnings for figures and tables that a curation leaves uncovered & \texttt{scale source check; skill curate-{}\allowbreak{}corpus} & Implemented \\
Local SCALE: the graph explorer sets up SCALE on the reader’s computer and connects to it & \texttt{scale serve -{}\allowbreak{}-{}\allowbreak{}install; graph explorer} & Implemented \\
Publication rights: quotation caps per source; withheld quotations kept as SHA-256 checksums with their lengths & \texttt{scale evidence report}, \texttt{scale evidence cap} & Implemented \\
Graph queries (YAML query plans) and evidence search (keyword and vector) & \texttt{scale graph query}, \texttt{scale graph search} & Implemented \\
Competency questions with expected answers, run on public examples & \texttt{scale domains cq} & Implemented \\
Schema change as one pull request with version change, migration rule, and tests; upgrade of curated graphs & \texttt{scale schema bump}, \texttt{scale graph upgrade}, \texttt{scale kg update} & Implemented \\
Review gate: one approval by a person; the pull request merges once required checks pass; agents never approve & \texttt{governance/\allowbreak{}review-{}\allowbreak{}policy.\allowbreak{}yaml} & Implemented \\
One publication into a graph; contribution to Catalysis Commons & \texttt{scale source start\textbar{}check\textbar{}finish}, \texttt{scale graph contribute} & Implemented \\
Any source (a publication, a laboratory table, or computed data) into a graph of one’s own; access levels checked before anything leaves the user’s machine & \texttt{scale add-{}\allowbreak{}source, scale data init; skill add-{}\allowbreak{}source} & Implemented \\
Link from a value to the cell of a data table that holds it; tabular data (CSV) compiled into records by a declarative mapping (schema 0.8.4) & \texttt{scale data add, scale data verify} & Implemented \\
A graph kept as one part per source and built on demand & \texttt{scale graph split, scale graph build} & Implemented \\
Queries across several graphs without merging them & \texttt{scale graph query -{}\allowbreak{}-{}\allowbreak{}graph} & Implemented \\
Graph computations on a graph’s links (routes, components, rankings), each result mapped back to its records and evidence & \texttt{scale graph compute} & Implemented \\
Plot data for comparisons of reported values; the explorer’s Analyze view & \texttt{scale graph plot-{}\allowbreak{}data; graph explorer} & Implemented \\
Tool access: command line, local HTTP with OpenAPI description, MCP server; installable package & \texttt{scale call}, \texttt{scale serve}, \texttt{scale mcp} & Implemented \\
People’s checks of curated records (who checked which records, wrong and missed fields) and reproducible sampling for checks & \texttt{scale review sample}; \texttt{record\_\allowbreak{}check} & Implemented (tooling) \\
TRACE-AI checklist read on curated records & \texttt{scale trace-{}\allowbreak{}ai} & Implemented \\
Extraction of records from a source by a language model & skills \texttt{curate-{}\allowbreak{}corpus}, \texttt{first-{}\allowbreak{}paper} & Model-assisted \\
Translation of a natural-language question into query plans & skill \texttt{query-{}\allowbreak{}graph}; graph explorer & Model-assisted \\
Answer loop for one question: the model writes a query plan, SCALE’s tools run it, and the model writes the answer from the returned rows, which code checks; at most five model calls by default & scale ask; graph explorer & Model-assisted \\
Agent drafting of schema changes and pull requests; team of agents on GitHub & skill \texttt{evolve-{}\allowbreak{}schema}; \texttt{@scale-{}\allowbreak{}agents} & Model-assisted \\
Conflict scans, coverage maps, and exports by agents & skills \texttt{scan-{}\allowbreak{}conflicts}, \texttt{map-{}\allowbreak{}coverage}, \texttt{export-{}\allowbreak{}graph} & Model-assisted \\
Graph explorer: browsing and evidence search (no key); questions and curation with the reader’s own API key & \url{https://trace-ai-org.github.io/scale/} & Implemented (browsing, search); model-assisted (questions, curation) \\
Contribution from the explorer through the contributor’s GitHub account; intake workflow for Catalysis Commons & \texttt{graphs/\allowbreak{}catal-{}\allowbreak{}commons/\allowbreak{}incoming/\allowbreak{}} & Implemented; hosted web service in development \\
Hosted web service: curation without the user’s own key; one-click contribution & \texttt{service/\allowbreak{}} & In development (not public) \\
Persistent identifiers (w3id.org/scale); archived releases with DOIs & — & Planned \\
Full unit conversion and basis reading in queries (query filters already convert compatible units); verified mappings to external vocabularies (QUDT, ChEBI, Voc4Cat) & — & Planned \\
LinkML and JSON Schema generation from SCALE specifications & — & Planned \\
Autonomous maintenance service & — & Planned \\
Machine learning on the graphs (link prediction, Bayesian optimization) & — & Future direction (main text) \\
\end{longtable}
\end{small}

\section*{S2. Using the SCALE Graph Explorer}
\phantomsection\addcontentsline{toc}{section}{S2. Using the SCALE Graph Explorer}

The graph explorer (\url{https://trace-ai-org.github.io/scale/}; Figure 2 of the main text) runs SCALE’s own Python code in the web browser through Pyodide, so a search or a query plan run there returns the same rows as the command-line tools. Browsing and searching need no installation or account. Figures S1–S3 and Figure 2 of the main text were captured from the public explorer on 11 December 2026, at release v0.5.0, when the methanol-synthesis graph follows schema 0.8.4. The explorer is redeployed with every change to the repository’s main branch and shows the current version of each graph, and the question box offers up to five questions to try, each made from the selected graph’s records and offered only when a query plan confirms that the graph can answer it.

\textbf{1.} \textbf{Pick a graph.} The left panel lists the curated graphs: the methanol-synthesis graph (all 105 in-scope sources published before 1966, including the 50 in copyright) and Catalysis Commons, the community graph. “Open a graph or bundle” opens a graph of the user’s own, such as one produced by curating a paper. For the selected graph, the panel shows its size, visibility, checksum, source folder, and schema version (Figure S1).

\textbf{2.} \textbf{Explore it.} The right panel filters the graph by record type and link type and shows their counts. Clicking a node shows its properties, its evidence (source, locator, and, where sharing is permitted, the verbatim quotation), and its neighbors; double-clicking expands its neighborhood.

\textbf{3.} \textbf{Search the evidence.} Without an API key, the search bar lists the evidence quotations that match the words typed, each with the record or link it supports, the source, the locator, and a match score (Figure S2a). A quotation cited by several records is listed once, with the number of other records that cite it. Selecting a result opens the record or link it supports, and the records it connects can be opened from there, such as the Example 2 test, in which each value is shown beside the text it was read from (Figure S2b). Because quotations from the 50 sources in copyright are withheld, the search matches only quotations from the 55 public-domain sources; the records of all 105 sources can still be browsed and queried.

\textbf{4.} \textbf{Ask questions in natural language.} After setting an API key for Anthropic, OpenAI, or OpenRouter (keys stay in the browser and are sent only to their provider), the user can ask questions that a language model answers with SCALE’s tools running in the page: the model writes a query plan, the tools run it, a plan that fails or finds nothing is revised using the tools’ diagnostics, and the model writes the answer from the returned rows, which code checks. An answer-depth control beside the question box sets how much is tried: Fast (the default; at most five model calls), Thorough (at most seven), or Deep (the full procedure of the query-graph skill, for exhaustive lists and proposals). Each answer gives a short summary and one statement per claim, each ending with citation numbers that point to a source and locator; a “Limits” line states what the graph could not answer, including that an absence is an absence in the graph, not in the literature; and the plans that were run can be expanded. Questions are best phrased naming the conditions that matter, for example, “Which Cu–Zn catalysts were tested at or below 300 °C, and what did they produce?”, “Has CO\textsubscript{2} hydrogenation to methanol over copper been reported, and in which sources?”, or “Which catalysts were found nearly inactive, and what reason did the authors give?”

\textbf{5.} \textbf{Curate a paper.} With a key set, “Add a source” reads a publication (a PDF or a DOI), a data file (CSV or Excel), or a graph file in the browser; for a publication, the model fills a graph with SCALE’s curation tools running in the page; the graph opens in the explorer, private to the user (Figure S3).

\textbf{6.} \textbf{Contribute and receive credit.} A curated graph can be proposed to Catalysis Commons from the explorer (Section S3). The “Contributors to catal-commons” list credits each contributor and scores contributions by the evidence-backed knowledge they add, weighted by how often other users’ questions, queries, and searches use it.

\begin{figure}[!tbp]
\centering
\includegraphics[width=\linewidth]{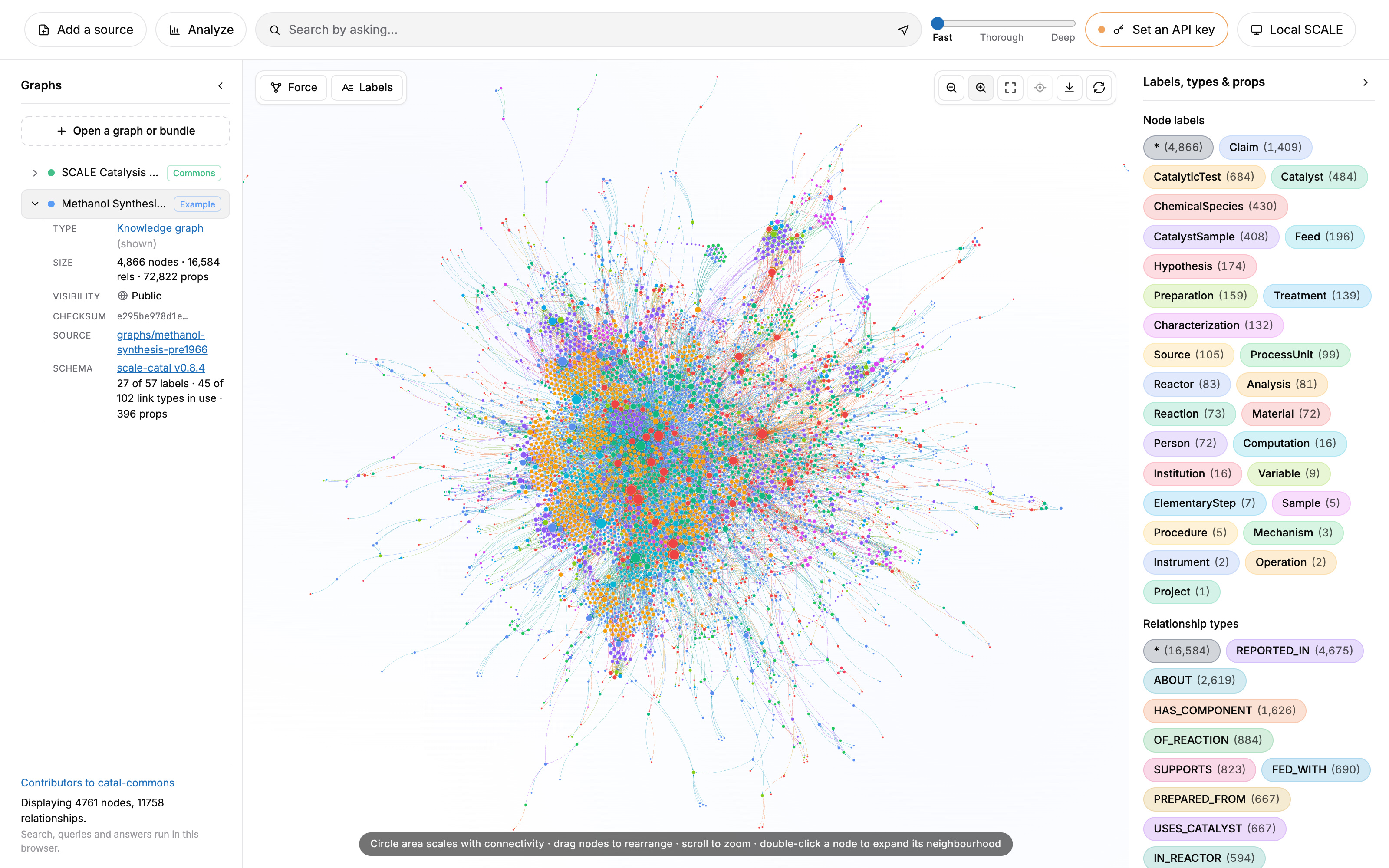}
\caption[]{The SCALE graph explorer at release v0.5.0 (11 December 2026) with the methanol-synthesis graph selected (4,866 records and 16,584 links; schema scale-catal 0.8.4). Left, available graphs and the metadata of the selected graph; center, the graph; right, record types and link types with their counts, which act as filters. The toolbar holds “Add a source”, “Analyze”, the question box with its answer-depth control, “Set an API key”, and “Local SCALE”, which connects the page to SCALE running on the user’s own computer. Screenshot of \url{https://trace-ai-org.github.io/scale/}.}
\end{figure}

\begin{figure}[!tbp]
\centering
\includegraphics[width=\linewidth]{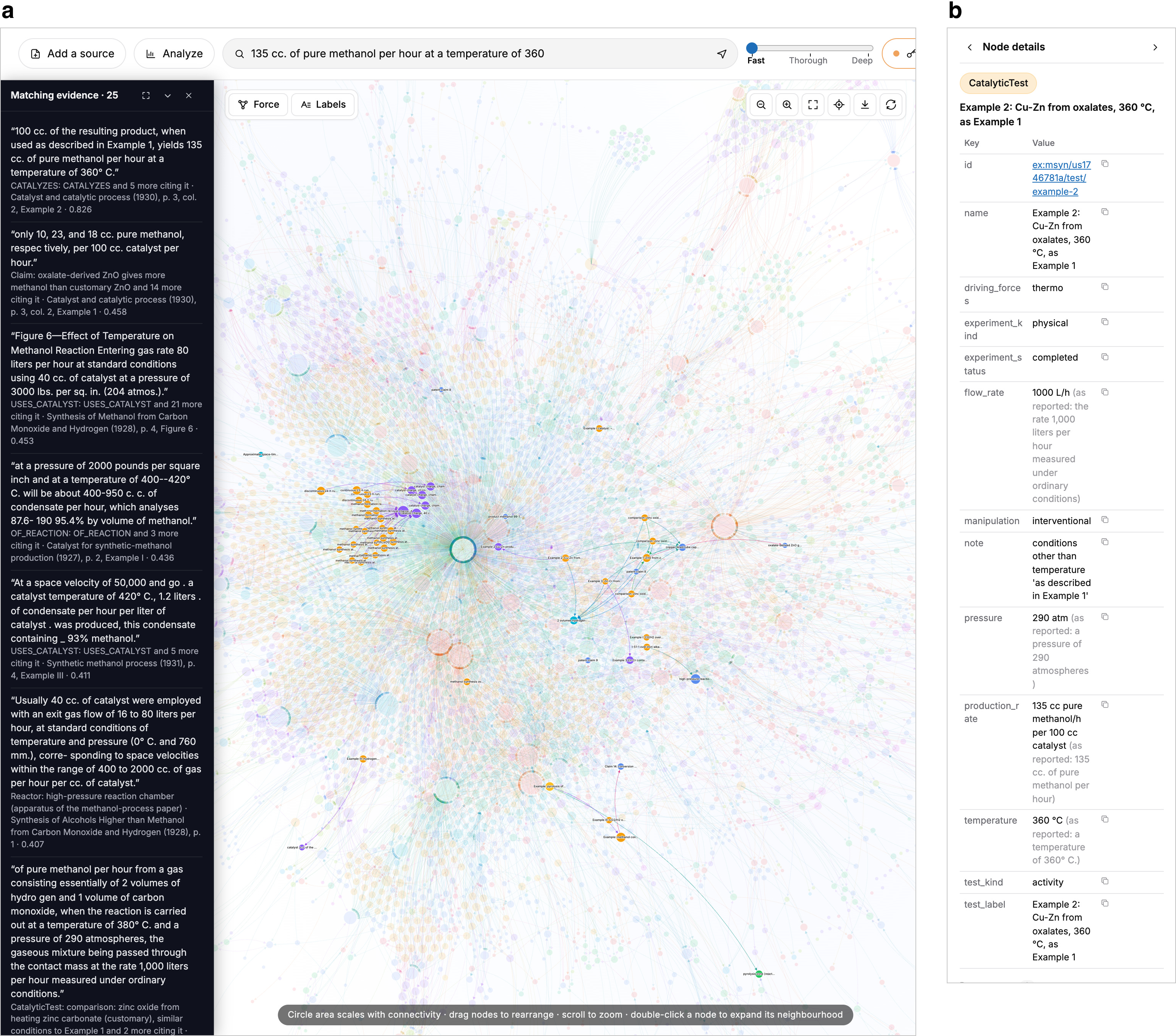}
\caption[]{(a) Evidence search without an API key for the words “135 cc. of pure methanol per hour at a temperature of 360.” Each result shows the verbatim quotation, the record or link it supports, the source (Lazier, “Catalyst and catalytic process,” 1930), the locator, and the match score; a quotation cited by several records is listed once, with the number of other records that cite it. (b) The record of the Example 2 catalytic test, reached from the first result, showing each value with the text it was read from.}
\end{figure}

\begin{figure}[!tbp]
\centering
\includegraphics[width=0.646\linewidth]{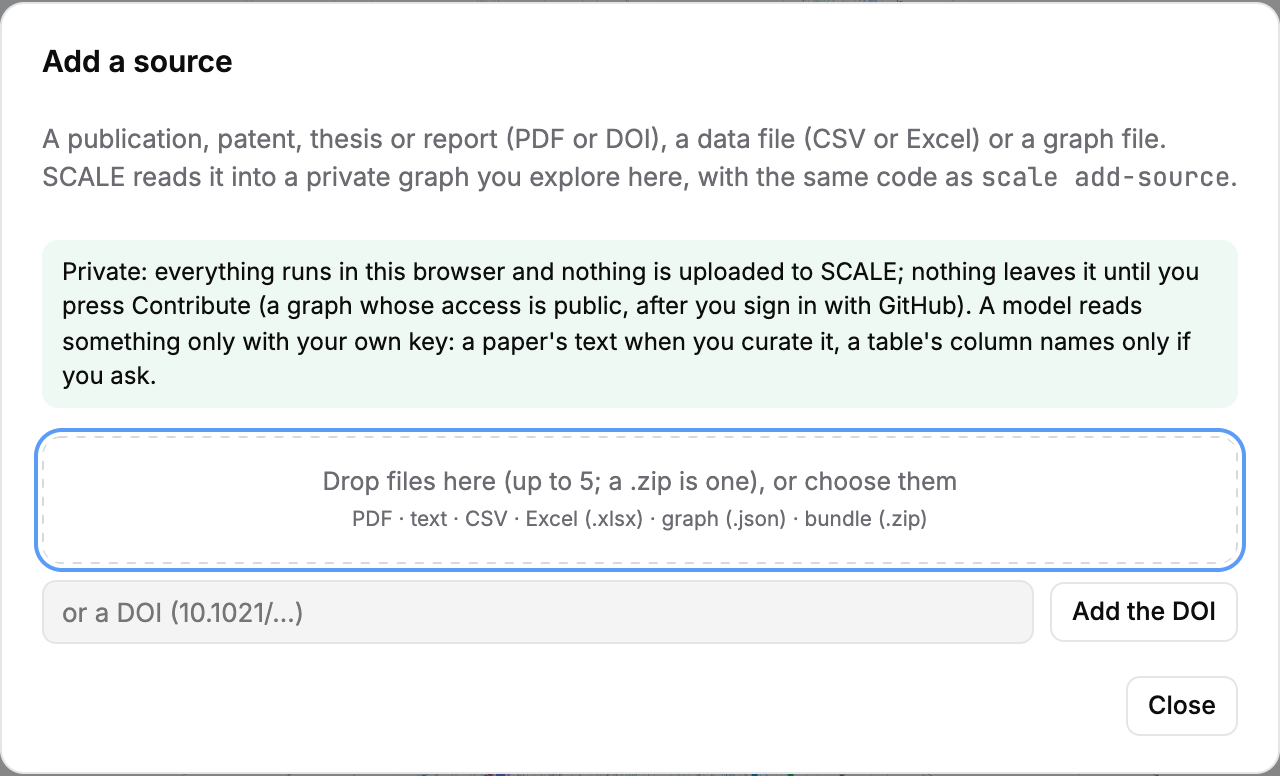}
\caption[]{The “Add a source” dialog. A publication, patent, thesis, or report (PDF or DOI), a data file (CSV or Excel), or a graph file is read into a private graph in the browser, with the same code as scale add-source. Nothing leaves the browser until the user presses Contribute, and a language model reads a paper’s text only with the user’s own API key. A hosted web service for curation without the user’s own key remains in development at release v0.5.0 (Table S2).}
\end{figure}

\section*{S3. Contributing a Paper}
\phantomsection\addcontentsline{toc}{section}{S3. Contributing a Paper}

Table S3 lists the routes for contributing a paper, and Table S4 lists the checks a contribution passes. Each route runs the same steps (Figure 3b of the main text): an agent extracts the paper into a graph, the tools check it, and the contributor reviews the result before anything is shared. In the developers’ experience, the agent’s work takes about an hour and the contributor’s checking about 20 minutes. Box S1 reproduces the prompt that a contributor can paste into any coding agent that can run commands; it also illustrates the kind of instructions that SCALE’s agent skills contain.

\begin{small}
\begin{longtable}{@{}>{\raggedright\arraybackslash}p{\dimexpr 0.498\linewidth-2\tabcolsep\relax}>{\raggedright\arraybackslash}p{\dimexpr 0.288\linewidth-2\tabcolsep\relax}>{\raggedright\arraybackslash}p{\dimexpr 0.214\linewidth-2\tabcolsep\relax}@{}}
\caption{\textbf{Routes for Contributing a Paper}}\\
\toprule
\textbf{Route} & \textbf{What is needed} & \textbf{Status} \\
\midrule
\endfirsthead
\multicolumn{3}{@{}l}{\textit{Table S3 (continued)}}\\
\toprule
\textbf{Route} & \textbf{What is needed} & \textbf{Status} \\
\midrule
\endhead
\bottomrule
\endlastfoot
\texttt{/\allowbreak{}first-{}\allowbreak{}paper \textless{}DOI\textgreater{}} in Claude Code, in a clone of the repository & Claude Code and uv & Available \\
Copy-paste prompt (Box S1) in Codex, Cursor, or another coding agent & A coding agent that can run commands, and uv & Available \\
“Add a source” in the graph explorer & An Anthropic, OpenAI, or OpenRouter API key & Available \\
“Contribute” in the graph explorer: the graph, with every quotation withheld on this route, is proposed as a pull request under the contributor’s GitHub login; an intake workflow adds it to Catalysis Commons in a pull request that credits the contributor and that a person reviews & A GitHub account & Available; one-click contribution through the hosted web service in development \\
\end{longtable}
\end{small}

\begin{small}
\begin{longtable}{@{}>{\raggedright\arraybackslash}p{\dimexpr 0.246\linewidth-2\tabcolsep\relax}>{\raggedright\arraybackslash}p{\dimexpr 0.203\linewidth-2\tabcolsep\relax}>{\raggedright\arraybackslash}p{\dimexpr 0.551\linewidth-2\tabcolsep\relax}@{}}
\caption{\textbf{Checks Applied to a Contribution}}\\
\toprule
\textbf{Check} & \textbf{Performed by} & \textbf{What it catches} \\
\midrule
\endfirsthead
\multicolumn{3}{@{}l}{\textit{Table S4 (continued)}}\\
\toprule
\textbf{Check} & \textbf{Performed by} & \textbf{What it catches} \\
\midrule
\endhead
\bottomrule
\endlastfoot
\texttt{scale source check} & Tool & Records that are not valid against the schema and the catalysis checklist; as warnings, the figures and tables of the source that no record covers \\
\texttt{scale review values} & Tool & Numbers that differ from their own printed text or are not printed in the quotations the record cites; exponents and ranges that differ from the printed ones (misread table cells, shifted columns, digits altered by optical character recognition) \\
\texttt{review-{}\allowbreak{}values.\allowbreak{}md} & Contributor & Every value on the review sheet: flagged values first, then values read from figures or written in words; every Claim (the authors’ statement, not the agent’s conclusion) \\
Quotation cap and licence checks & Continuous integration & Quoted text beyond what the source’s rights allow \\
Pull-request review & A SCALE reviewer & Anything left; one approval, after which the pull request merges once the required checks pass \\
\end{longtable}
\end{small}

\textbf{Box S1. Prompt for Contributing a Paper with Any Coding Agent} (reproduced from CONTRIBUTE.md in the repository)

\begin{codeblock}
\begin{Verbatim}[breaklines,breakanywhere,fontsize=\footnotesize]
Contribute one paper to the SCALE catalysis knowledge base (github.com/trace-ai-org/scale).
Paper: <DOI, or path to the PDF>
Also read (optional): <paths to the SI, data files and their column dictionaries>
My GitHub login, for credit: <login>

Work in this order and stop where I say stop.

1. Setup. Below, SCALE means the command
   `uvx --from "scale-catal[pdf,search] @ git+https://github.com/trace-ai-org/scale" scale-catal`.
   Run `SCALE call status`. Then read the curation procedure, `SCALE call skills '{"name": "curate-corpus"}'`,
   and follow it exactly for everything below.
2. Start. `SCALE source start --doi <DOI>` (or `--pdf <file>`). Work only in the folder it creates.
3. Curate. Fill the graph from the paper (and SI/data). Rules that matter most:
   - every value as printed, with its unit and `as_reported` text; never convert units or fill a typical value;
   - every node and link cites a short verbatim quote with its page/table/figure locator;
   - measurements, the authors' interpretations (Claim) and any proposal (Hypothesis) are separate records;
   - record failed and inactive runs as tests with their conditions - do not drop them;
   - unknown values get `not_reported` with a `missing_reason`; "below detection limit", "0" and "not reported"
     stay different;
   - for every table, render the page (`SCALE pages render`) and read the image as well as the text layer.
4. Check. Run `SCALE source check <folder> --derive-links` until it reports zero errors.
   Then run `SCALE review values <folder>/<slug>.graph.json --out <folder>/review-values.md`.
   For every FLAGGED value, re-read the source and either fix the record or explain in one line why it is right.
   This is machine validation: it cannot see a value copied with its quote from the wrong table column. For the key
   results the reviewer checks the original independently: `--template` writes a checks file; the reviewer fills in
   the row, column, comparison basis and the value read there, and `--checks <file> --strict` reports each key value
   `reviewed`, `rejected` or `held`.
   Then run `SCALE source digest <folder> --out <folder>/digest.md`.
5. STOP. Show me digest.md (what was tested and under which conditions, whether SCALE already reports the same
   catalysts and reactions - "not found" means not in SCALE's graphs, not new - and the negative results), the
   review sheet path, every Claim and Hypothesis with its quote, and anything you left `not_reported` or in
   `unmodeled`. Wait for me to check the review sheet against the paper.
6. Only after I say "approved": run `SCALE source finish <folder> --public`, then show me the
   dry run of `SCALE graph contribute <folder>/<slug>.graph.json --to graphs/catal-commons` in a clone of the
   repository. Do not use --write, push, or open a pull request until I say so.
\end{Verbatim}
\end{codeblock}

The contributor’s check (step 5 of the prompt; “Review” in Figure 3b of the main text) is guided by review-values.md, which lists every recorded number beside the text it rests on. Flagged rows come first, each naming the kind of disagreement (a number that is not a reading of its printed text, a number that the cited quotations do not print, or an exponent or range that differs from the printed one), followed by values that cannot be verified automatically (read from a figure, written in words, or with withheld quotations); finally, the contributor reads every Claim to confirm that it states what the authors said. The tools only compare values with their sources; for the key results of a paper, a reviewer also checks each value against the original, and the tools record each such value as reviewed, rejected, or held.

\section*{S4. Methanol-Synthesis Case Study: Corpus, Query Plans, and Returned Evidence}
\phantomsection\addcontentsline{toc}{section}{S4. Methanol-Synthesis Case Study: Corpus, Query Plans, and Returned Evidence}

\subsection*{S4.1. Corpus and Graph}
\phantomsection\addcontentsline{toc}{subsection}{S4.1. Corpus and Graph}

The corpus is frozen in a manifest (\texttt{graphs/\allowbreak{}methanol-{}\allowbreak{}synthesis-{}\allowbreak{}pre1966/\allowbreak{}literature/\allowbreak{}sources.\allowbreak{}json}) that lists every candidate source with its status under the cutoff (Table S5). A source is in scope when it was published or publicly disclosed before 1 January 1966; patents are dated by the grant date printed on them, not by their priority date. The manifest records the publication or grant date of every source and, separately, the priority date of 78 sources, and it identifies the PDF of each in-scope source by its SHA-256 digest.

\begin{small}
\begin{longtable}{@{}>{\raggedright\arraybackslash}p{\dimexpr 0.370\linewidth-2\tabcolsep\relax}>{\raggedright\arraybackslash}p{\dimexpr 0.107\linewidth-2\tabcolsep\relax}>{\raggedright\arraybackslash}p{\dimexpr 0.524\linewidth-2\tabcolsep\relax}@{}}
\caption{\textbf{Methanol-Synthesis Corpus}}\\
\toprule
\textbf{Category} & \textbf{Sources} & \textbf{Notes} \\
\midrule
\endfirsthead
\multicolumn{3}{@{}l}{\textit{Table S5 (continued)}}\\
\toprule
\textbf{Category} & \textbf{Sources} & \textbf{Notes} \\
\midrule
\endhead
\bottomrule
\endlastfoot
Candidate sources & 178 & Each listed with its status and, where excluded, the reason \\
In scope & 105 & Published 1923–1965 (54 journal articles, 39 patents, 12 theses or reports); every curated record is in the public graph \\
of which public domain (United States) & 55 & 16 articles (1923–1930), 38 U.S. patents (1925–1960), 1 Polish patent (1928); all quotations kept in the public graph \\
of which in copyright & 50 & Records public; quotations withheld and kept as SHA-256 checksums and lengths \\
Held-out targets & 10 & ICI’s commercialization of low-pressure Cu/ZnO/Al\textsubscript{2}O\textsubscript{3} methanol synthesis and later work \\
Not retrieved & 58 & Text not obtained (for example, German patent DE462837C) \\
Off scope & 4 & No test of CO or CO\textsubscript{2} hydrogenation and no claim resting on one \\
After the cutoff & 1 & — \\
\end{longtable}
\end{small}

The graph holds 4,866 records and 16,584 links (72,822 properties at release v0.5.0). The records curated from each source are kept as one part per source and joined by 261 shared records, such as chemical species, reactions, people, and institutions; for example, 33 sources refer to the shared record for copper and 86 to that for CO hydrogenation to methanol. The most frequent record types are Claim (1,409), CatalyticTest (684), Catalyst (484), ChemicalSpecies (430), CatalystSample (408), Feed (196), Hypothesis (174), Preparation (159), Treatment (139), Characterization (132), and Source (105); the most frequent link types are REPORTED\_IN (4,675), ABOUT (2,619), HAS\_COMPONENT (1,626), OF\_REACTION (884), SUPPORTS (823), FED\_WITH (690), PREPARED\_FROM (667), USES\_CATALYST (667), IN\_REACTOR (594), and HAS\_FORMULATION (404).

The graph was curated under schema version 0.2.0 and upgraded mechanically to 0.8.2; every record identifier was kept, and one migration rule moved 47 composition values given in mass or amount units. The 55 public-domain sources were then re-read from their page texts where version 0.8.2 asks for more than the original curation recorded. In that re-reading, 268 values gained a citation of the sentence that states them, 216 values were filled from the source (for example, the species of 173 conversions and yields), and 1,081 values were recorded as not stated, including 393 pressures that do not say whether they are gauge or absolute, 249 gas flows and space velocities that do not state the conditions at which their volumes are counted, 204 space velocities without a definition, and 234 compositions whose basis is not stated where they are printed. The 50 sources in copyright were not re-read. The graph was then upgraded to schema 0.8.4, which changed only its version: neither 0.8.3 (a synthesis function that the graph does not use) nor 0.8.4 (a link from a value to a data-table cell) concerns its records, so every record and link is unchanged, and nothing was re-read. The repository keeps no PDF or page text of any source; the graph keeps the quotations of the public-domain sources, and the manifest identifies each source’s PDF by its digest.

Under release v0.5.0 (schema 0.8.4), the graph validates against its schema with 0 errors and 111 warnings (\texttt{scale graph validate graphs/\allowbreak{}methanol-{}\allowbreak{}synthesis-{}\allowbreak{}pre1966}). The stricter catalysis reporting checklist, which states what a record must and should report, checks 1,223 records: 112 required items are missing (for example, a test whose source does not state its pressure, recorded as not reported), and 3,735 of 7,983 recommended items (47\%) are filled. Of the 24 reactions and elementary steps with recorded participants, 7 are balanced in atoms and 17 cannot be checked automatically. These figures quantify gaps in the curated graph, including context omitted by the sources; they are reported, not hidden.

\subsection*{S4.2. Query Plans}
\phantomsection\addcontentsline{toc}{subsection}{S4.2. Query Plans}

Listings S1–S3 give the complete query plans behind the three questions in Figure 4 of the main text. Plans 1 and 3 are distributed with the repository (\texttt{graphs/\allowbreak{}methanol-{}\allowbreak{}synthesis-{}\allowbreak{}pre1966/\allowbreak{}queries/\allowbreak{}}); plan 2 adds a copper filter to the repository’s plan \texttt{q2b-{}\allowbreak{}inhibited-{}\allowbreak{}by.\allowbreak{}yaml} and is given here in full. Each plan can be rerun from the repository root (plan 2 after Listing S2 is saved to a file), for example:

\begin{codeblock}
\begin{Verbatim}[breaklines,breakanywhere,fontsize=\footnotesize]
scale graph query graphs/methanol-synthesis-pre1966 \
    graphs/methanol-synthesis-pre1966/queries/q1-copper-lower-temperature.yaml --format markdown
\end{Verbatim}
\end{codeblock}

\textbf{Listing S1. Query plan for question 1} (q1-copper-lower-temperature.yaml)

\begin{codeblock}
\begin{Verbatim}[breaklines,breakanywhere,fontsize=\footnotesize]
question: What evidence published before 1966 supports retaining Cu while seeking lower-temperature methanol
  synthesis?
note: first question
match:
  label: CatalyticTest
  as: test
steps:
- from: test
  edge: USES_CATALYST
  to: CatalystSample
  as: sample
- from: sample
  edge: HAS_FORMULATION
  to: Catalyst
  as: catalyst
- from: catalyst
  edge: HAS_COMPONENT
  to: ChemicalSpecies
  as: copper
  where:
  - prop: formula
    op: in
    value:
    - Cu
    - CuO
    - Cu2O
- from: test
  edge: OF_REACTION
  to: Reaction
  as: reaction
  where:
  - prop: id
    op: in
    value:
    - ex:msyn/reaction/co-hydrogenation-to-methanol
    - ex:msyn/reaction/co2-hydrogenation-to-methanol
where:
- var: test
  prop: temperature
  op: exists
published_before: '1966-01-01'
return:
- catalyst.name
- test.name
- test.temperature
- test.pressure
- test.space_velocity
- test.production_rate
- test.space_time_yield
- test.yield
- test.conversion
- reaction.equation
evidence: true
order_by:
- var: test
  prop: temperature
limit: 60
\end{Verbatim}
\end{codeblock}

\textbf{Listing S2. Query plan for question 2} (q2c-cu-inhibited-by.yaml; provided here)

\begin{codeblock}
\begin{Verbatim}[breaklines,breakanywhere,fontsize=\footnotesize]
question: Which feed contaminants did sources before 1966 report as poisoning or inhibiting Cu-containing methanol catalysts?
match:
  label: Catalyst
  as: catalyst
steps:
- from: catalyst
  edge: HAS_COMPONENT
  to: ChemicalSpecies
  as: cu
  where:
  - prop: name
    op: matches
    value: (?i)^(cu|cuo|cu2o)$|copper|cupric|cuprous
- from: catalyst
  edge: INHIBITED_BY
  to: ChemicalSpecies
  as: poison
published_before: '1966-01-01'
return:
- catalyst.name
- poison.name
- poison.formula
evidence: true
evidence_vars:
- catalyst
limit: 200
\end{Verbatim}
\end{codeblock}

\textbf{Listing S3. Query plan for question 3} (q4-co2-feedstock.yaml)

\begin{codeblock}
\begin{Verbatim}[breaklines,breakanywhere,fontsize=\footnotesize]
question: Was CO2 known before 1966 to yield methanol, over which catalysts and at what conditions?
note: third question (Kume, Abe and Tanioka 1959 is held out by the cutoff)
match:
  label: CatalyticTest
  as: test
steps:
- from: test
  edge: FED_WITH
  to: Feed
  as: feed
- from: feed
  edge: HAS_COMPONENT
  to: ChemicalSpecies
  as: co2
  where:
  - prop: formula
    op: eq
    value: CO2
  edge_where:
  - prop: role
    op: eq
    value: reactant
- from: test
  edge: USES_CATALYST
  to: CatalystSample
  as: sample
  optional: true
- from: sample
  edge: HAS_FORMULATION
  to: Catalyst
  as: catalyst
  optional: true
published_before: '1966-01-01'
return:
- test.name
- catalyst.name
- feed.name
- test.temperature
- test.pressure
- test.yield
- test.conversion
evidence: true
limit: 60
\end{Verbatim}
\end{codeblock}

Note: the \texttt{note} field in the repository’s file for Listing S3 is outdated. The study by Kume, Abe, and Tanioka (1959) is within the cutoff and is returned by this query (Table S8).

\subsection*{S4.3. Returned Rows, Evidence, and Limits}
\phantomsection\addcontentsline{toc}{subsection}{S4.3. Returned Rows, Evidence, and Limits}

Every query result reports its row count and ends with the limits printed by the tools (Table S6). The row count is the number of matches before the plan’s limit, which caps only the rows printed (limit: 60 for plans 1 and 3); when it does, the tools say so in the limits. Table S7 traces one returned row of question 1, Lazier’s Example 2 test, back to the evidence for the test, sample, catalyst, and links on its path, which is the path an answer follows when it cites this row. The Zn–Cr row shown beside it in Figure 4 of the main text (Lazier’s Example 3, 85 cc of methanol h⁻¹ per 100 cc of catalyst at 380 °C) is not returned by plan 1, which requires a Cu-containing catalyst; it is reached from the Example 2 catalyst through the COMPARED\_WITH link that the patent supports (p. 3, col. 2, Examples 2 and 3). Table S8 lists representative rows for each question. Quotations from sources in copyright are withheld in the public graph and kept only as a SHA-256 checksum and length; their locators remain, and anyone holding the source can restore them and verify them against the checksum (\texttt{scale evidence rehydrate}). Of the three patents discussed with question 2 in the main text, only U.S. patent 1,681,751 (1928) is in the graph; German patent DE462837C was not retrieved (Table S5), and U.S. patent 3,063,936 (1962) is not among the candidate sources, so neither appears in the returned rows.

\begin{small}
\begin{longtable}{@{}>{\raggedright\arraybackslash}p{\dimexpr 0.246\linewidth-2\tabcolsep\relax}>{\raggedright\arraybackslash}p{\dimexpr 0.139\linewidth-2\tabcolsep\relax}>{\raggedright\arraybackslash}p{\dimexpr 0.615\linewidth-2\tabcolsep\relax}@{}}
\caption{\textbf{Query Results and the Limits Printed by the Tools}}\\
\toprule
\textbf{Question} & \textbf{Rows (sources)} & \textbf{Limits printed with the result} \\
\midrule
\endfirsthead
\multicolumn{3}{@{}l}{\textit{Table S6 (continued)}}\\
\toprule
\textbf{Question} & \textbf{Rows (sources)} & \textbf{Limits printed with the result} \\
\midrule
\endhead
\bottomrule
\endlastfoot
1. Cu-containing catalysts at lower temperature & 236 (23) & An absence is an absence in this graph, not in the literature.\newline{}33 comparisons in steps could not be made because a value is missing or not comparable (not\_curated 33); 69 rows were left out by a required step because of them; see coverage.not\_evaluated\_in\_steps and each step's left\_out\_by\_reason.\newline{}870 returned fields are not reported or not curated (each record's field once); see missing\_context.\newline{}The plan's limit kept 60 of 236 rows: the answer is incomplete until the plan runs with a larger limit. \\
2. Feed contaminants that poison or inhibit Cu-containing catalysts & 47 (17) & An absence is an absence in this graph, not in the literature.\newline 13 returned fields are not reported or not curated (each record's field once); see missing\_context. \\
3. CO\textsubscript{2} as a methanol feedstock & 135 (23) & An absence is an absence in this graph, not in the literature.\newline{}228 returned fields are not reported or not curated (each record's field once); see missing\_context.\newline{}The plan's limit kept 60 of 135 rows: the answer is incomplete until the plan runs with a larger limit. \\
\end{longtable}
\end{small}

\begin{small}
\begin{longtable}{@{}>{\raggedright\arraybackslash}p{\dimexpr 0.278\linewidth-2\tabcolsep\relax}>{\raggedright\arraybackslash}p{\dimexpr 0.160\linewidth-2\tabcolsep\relax}>{\raggedright\arraybackslash}p{\dimexpr 0.562\linewidth-2\tabcolsep\relax}@{}}
\caption{\textbf{Evidence Path for One Returned Row: Lazier, U.S. Patent 1,746,781 (1930), Example 2}}\\
\toprule
\textbf{Record or link} & \textbf{Locator} & \textbf{Verbatim quotation} \\
\midrule
\endfirsthead
\multicolumn{3}{@{}l}{\textit{Table S7 (continued)}}\\
\toprule
\textbf{Record or link} & \textbf{Locator} & \textbf{Verbatim quotation} \\
\midrule
\endhead
\bottomrule
\endlastfoot
CatalyticTest (Example 2 test) & p. 3, col. 2, Example 2 & “100 cc. of the resulting product, when used as described in Example 1, yields 135 cc. of pure methanol per hour at a temperature of 360° C.” \\
CatalyticTest (Example 2 test) & p. 3, col. 2, Example 1 & “when the reaction is carried out at a temperature of 380° C. and a pressure of 290 atmospheres, the gaseous mixture being passed through the contact mass at the rate 1,000 liters per hour measured under ordinary conditions.” \\
CatalystSample (Example 2 batch) & p. 3, col. 2, Example 2 & “100 cc. of the resulting product, when used as described in Example 1, yields 135 cc. of pure methanol per hour at a temperature of 360° C.” \\
Catalyst (Cu–Zn from oxalates) & p. 3, col. 2, Example 2 & “A solution containing equal parts by weight of zinc nitrate and copper nitrate is precipitated at a temperature of 70° C. with a solution containing an excess of ammonium oxalate.” \\
Catalyst (Cu–Zn from oxalates) & p. 3, col. 2, Example 2 & “The precipitate is filtered, washed, dried, and heated in an atmosphere of hydro gen to a temperature of 400° C.” \\
link USES\_CATALYST (test → sample) & p. 3, col. 2, Example 2 & “100 cc. of the resulting product, when used as described in Example 1, yields 135 cc. of pure methanol per hour at a temperature of 360° C.” \\
link HAS\_FORMULATION (sample → catalyst) & p. 3, col. 2, Example 2 & “A solution containing equal parts by weight of zinc nitrate and copper nitrate is precipitated at a temperature of 70° C. with a solution containing an excess of ammonium oxalate.” \\
link HAS\_COMPONENT (catalyst → copper) & p. 3, col. 2, Example 2 & “A solution containing equal parts by weight of zinc nitrate and copper nitrate is precipitated at a temperature of 70° C. with a solution containing an excess of ammonium oxalate.” \\
link HAS\_COMPONENT (catalyst → copper) & p. 2, col. 1 & “The oxalates of those metals whose oxides are most easily reduced by hydrogen, for exam ple, the oxalates of silver, copper, and cad mium, yield the elementary metal in a spongy form when heated,” \\
link OF\_REACTION (test → CO hydrogenation to methanol) & p. 3, col. 2, Example 1 & “100 cc. of this preparation when placed in a copper-lined tube capable of withstanding high pressures, yields a distillate containing 70 cc. of pure methanol per hour from a gas consisting essentially of 2 volumes of hydro gen and 1 volume of carbon monoxide,” \\
\end{longtable}
\end{small}

\begin{small}
\begin{longtable}{@{}>{\raggedright\arraybackslash}p{\dimexpr 0.123\linewidth-2\tabcolsep\relax}>{\raggedright\arraybackslash}p{\dimexpr 0.411\linewidth-2\tabcolsep\relax}>{\raggedright\arraybackslash}p{\dimexpr 0.466\linewidth-2\tabcolsep\relax}@{}}
\caption{\textbf{Representative Returned Rows}}\\
\toprule
\textbf{Question} & \textbf{Row (catalyst; conditions; result)} & \textbf{Evidence (source; locator; quotation)} \\
\midrule
\endfirsthead
\multicolumn{3}{@{}l}{\textit{Table S8 (continued)}}\\
\toprule
\textbf{Question} & \textbf{Row (catalyst; conditions; result)} & \textbf{Evidence (source; locator; quotation)} \\
\midrule
\endhead
\bottomrule
\endlastfoot
1 & Zn–Cr–Cu catalyst (atomic ratio 1:0.49:0.16); 160–230 °C; near atmospheric pressure (lowest-temperature row) & Saida and Ozaki, “Kinetics and Isotope Effect in Methanol Synthesis at Low Pressures,” \textit{Bull. Chem. Soc. Jpn.} 1964, doi:10.1246/bcsj.37.1817; p. 2; quotation withheld (in copyright) \\
1 & Cu–Zn from co-precipitated oxalates (Example 2); 360 °C; 290 atm; 135 cc of methanol h\textsuperscript{−1} per 100 cc of catalyst & U.S. patent 1,746,781 (1930); p. 3, col. 2, Example 2; “100 cc. of the resulting product, when used as described in Example 1, yields 135 cc. of pure methanol per hour at a temperature of 360° C.” \\
2 & Copper with a fluoride of Ca, Ba, Sr, or Mg; inhibited by volatile iron compounds & U.S. patent 1,681,751 (1928); p. 1; “My new catalysts for this synthesis are composed of copper and a fluoride of one [o]f the metals of the group co…” \\
2 & ZnO–CuO–Al\textsubscript{2}O\textsubscript{3} (36:44:20) on metallic copper; inhibited by catalyst poisons in the unpurified gas (not identified) & Lewis and Frölich, \textit{Ind. Eng. Chem.} 1928, doi:10.1021/ie50219a021; p. 2; “the data reported below were all obtained with a mixture originally consisting of 36 per cent zinc oxide, 44 …” \\
2 & Three-component Zn–Cr–Cu oxide catalyst; inhibited by sulfur & Uchida et al., \textit{Bull. Chem. Soc. Jpn.} 1962, doi:10.1246/bcsj.35.1400; p. 2; quotation withheld (in copyright) \\
2 & CuO–Cr\textsubscript{2}O\textsubscript{3} catalyst; inhibited by hydrogen sulfide and phosphine & TU Delft process-design report, “Verslag processchema methanol fabriek” (1960); p. 11; quotation withheld (in copyright) \\
3 & Cu–Zn–alumina (2:3:5); 330 °C; initial 660 atm; H\textsubscript{2}/CO\textsubscript{2} molar ratios 0.73, 1.71, 2.03, 3.06, 5.02, 8.05, 12.7, and 29.6 (eight runs) & Kume, Abe, and Tanioka, \textit{J. Soc. Chem. Ind. Jpn.} 1959, doi:10.1246/nikkashi1898.62.7\_939; Figs. 5 and 6, pp. 2–3; quotations withheld (in copyright) \\
3 & Mn–Cu–Cr and Zn–Cu–Cr catalysts, some with diatomaceous earth or acid clay; 190–400 °C; 150–200 atm (24 runs) & “Synthesis of Methanol from Carbon Dioxide and Hydrogen. I,” \textit{J. Soc. Chem. Ind. Jpn.} 1952, doi:10.1246/nikkashi1898.55.287; p. 2, Table 1; quotations withheld (in copyright) \\
\end{longtable}
\end{small}

\section*{S5. Automated Validation and Human Checks}
\phantomsection\addcontentsline{toc}{section}{S5. Automated Validation and Human Checks}

\textbf{Value check.} To illustrate the automated value check (Table S4), we changed the temperature of the Example 2 test in a copy of the public-domain graph from 360 °C to 630 °C and ran \texttt{scale review values} (v0.5.0). The record was flagged with two failed checks, reported as “value 630 is not a reading of as\_reported ‘a temperature of 360° C.’” and “neither the value nor its as\_reported text is printed in the quotes this record cites (cite the passage that states it).” On the unmodified public-domain part of the graph (55 sources), the value check examined 3,315 numeric values: 3,085 (93.1\%) were confirmed against their printed text and the quotations they cite; 223 (6.7\%) could not be verified automatically and were routed to a person (160 read from plotted figures, 54 whose cited text prints no number, and 9 ranges whose bounds the cited quotations do not print as such); and 7 (0.2\%) were flagged. Of the seven flags, three arise where optical character recognition garbled the printed number and the recorded text preserves it (3½ h printed as “3 1/\textless{}¡ hours”, 1¾ h, and 3.68 × 10\textsuperscript{−4}), two where the value was derived from the text (a sign and a count of reactor vessels), one where the printed amount (“.190 cubic centimeters”) is ambiguous, and one where the recorded range (20 to 30 mol of chromium) differs from the printed text (“380-20 moles of chromium”).

These checks test whether recorded values agree with their sources; they cannot detect a value copied together with its quotation from the wrong table column, and they do not measure recall, that is, whether every relevant value in a source was recorded. The tools therefore also support people’s checks of curated records: \texttt{scale review sample} draws a reproducible sample of records, and \texttt{record\_\allowbreak{}check} entries store who checked which records, when, against what, and which fields were wrong or missing, from which the precision and recall of extraction can be computed. A systematic evaluation with independently annotated sources is planned, as described in the main text (Community governance and framework evaluation).

\textbf{Schema checks.} Every check of the schema is tested with deliberately invalid documents, each containing one defect, which the tools must reject with the stated error. Table S9 lists ten of them; the full list is in \texttt{domain/\allowbreak{}tests/\allowbreak{}fixtures/\allowbreak{}invalid/\allowbreak{}expect.\allowbreak{}yaml}.

\begin{small}
\begin{longtable}{@{}>{\raggedright\arraybackslash}p{\dimexpr 0.246\linewidth-2\tabcolsep\relax}>{\raggedright\arraybackslash}p{\dimexpr 0.289\linewidth-2\tabcolsep\relax}>{\raggedright\arraybackslash}p{\dimexpr 0.466\linewidth-2\tabcolsep\relax}@{}}
\caption{\textbf{Examples of Records the Schema Rejects}}\\
\toprule
\textbf{Defect (fixture)} & \textbf{Error reported} & \textbf{Why the schema rejects it} \\
\midrule
\endfirsthead
\multicolumn{3}{@{}l}{\textit{Table S9 (continued)}}\\
\toprule
\textbf{Defect (fixture)} & \textbf{Error reported} & \textbf{Why the schema rejects it} \\
\midrule
\endhead
\bottomrule
\endlastfoot
dangling-link & does not resolve & A link must join two records of the document; a target that is no record is a broken graph. \\
unknown-property & is not declared for this type & Curators never invent attributes; what the schema cannot express goes in the record's unmodeled list. \\
value-without-status & a value needs a status & A value says whether it is present or why it is missing; a bare number hides missingness. \\
enum-value-not-allowed & is not one of & An enumerated property takes one of its listed values, so that queries can rely on them. \\
edge-endpoint-not-allowed & USES\_CATALYST source must be & An edge type joins only the labels it declares; a source document does not use a catalyst. \\
evidence-without-locator & evidence needs locator & Evidence says where in the source a statement is (section, table, figure), so that a reader can check it. \\
reported-in-without-evidence & is not backed by its evidence & REPORTED\_IN is derived from a record's evidence; a link that no evidence backs asserts a source without proof. \\
temperature-in-kg & unit 'kg' is mass (M), not a dimension of temperature & A value is in a unit of its property's kind (the quantity contract); a temperature in kilograms is no temperature, whatever its number. \\
fraction-in-mol-per-litre & unit 'mol/L' is amount\_concentration (L-3 N), not a dimension of composition\_fraction & A fraction is a dimensionless share of the whole; a concentration in mol/L is HAS\_COMPONENT.concentration, so the two are never compared as one quantity. \\
result-without-variable & a result entry names its variable & A result says what it is a value of (a Variable, whose quantity\_kind gives its contract), so that a yield is never read as a selectivity. \\
\end{longtable}
\end{small}

\end{document}